\documentclass[a4paper,twocolumn,11pt,unpublished,nopdfoutputerror]{quantumarticle}
\ifdefined\pdfoutput
\pdfoutput=1
\usepackage[utf8]{inputenc}
\fi
\usepackage[T1]{fontenc}
\usepackage[english]{babel}
\usepackage{amsmath,amssymb,mathtools}
\usepackage{amsthm}
\theoremstyle{definition}
\newtheorem{theorem}{Theorem}
\newtheorem{lemma}{Lemma}
\usepackage{graphicx,booktabs,tikz,float}
\usepackage[numbers,sort&compress]{natbib}
\usepackage{microtype}
\usetikzlibrary{arrows.meta,calc,positioning,decorations.pathreplacing}
\usepackage{hyperref}
\hypersetup{pdftitle={Quantum-classical Correspondence and Additive
    Separability for All-Unitary Linear Computing},pdfauthor={Ihar
    Babushkin, Oliver Melchert, Ayhan Demircan and Uwe Morgner}}
\newcommand{\ket}[1]{\lvert #1\rangle}
\newcommand{\bra}[1]{\langle #1\rvert}
\newcommand{\Tr}{\operatorname{Tr}}
\newcommand{\Span}{\operatorname{span}}

\newcommand{\norm}[1]{\lVert #1\rVert}
\newcommand{\mean}[1]{\langle #1\rangle}

\newcommand{\vect}[1]{\boldsymbol #1}
\newcommand{\refeqm}[1]{Eq.~\ref{#1}}
\newcommand{\reffig}[1]{Fig.~\ref{#1}}

\begin{document}
\title{Quantum-classical Correspondence and Independence of Input
  Preparation for All-Unitary Linear Computing} \author{Ihar
  Babushkin} \email{babushkin@iqo.uni-hannover.de}
\affiliation{Institute of Quantum Optics, Leibniz University Hannover,
  Welfengarten 1, 30167 Hannover, Germany} \affiliation{Cluster of
  Excellence PhoenixD (Photonics, Optics, and Engineering---Innovation
  Across Disciplines), Leibniz University Hannover, Welfengarten 1,
  30167 Hannover, Germany} \author{Oliver Melchert}
\affiliation{Institute of Quantum Optics, Leibniz University Hannover,
  Welfengarten 1, 30167 Hannover, Germany} \affiliation{Cluster of
  Excellence PhoenixD (Photonics, Optics, and Engineering---Innovation
  Across Disciplines), Leibniz University Hannover, Welfengarten 1,
  30167 Hannover, Germany} \author{Ayhan Demircan}
\affiliation{Institute of Quantum Optics, Leibniz University Hannover,
  Welfengarten 1, 30167 Hannover, Germany} \affiliation{Cluster of
  Excellence PhoenixD (Photonics, Optics, and Engineering---Innovation
  Across Disciplines), Leibniz University Hannover, Welfengarten 1,
  30167 Hannover, Germany} \author{Uwe Morgner} \affiliation{Institute
  of Quantum Optics, Leibniz University Hannover, Welfengarten 1,
  30167 Hannover, Germany} \affiliation{Cluster of Excellence PhoenixD
  (Photonics, Optics, and Engineering---Innovation Across
  Disciplines), Leibniz University Hannover, Welfengarten 1, 30167
  Hannover, Germany} \date{Revised draft --- 30 November 2026}
\maketitle
\begin{abstract}
  Here we notice a remarkable quantum-classical correspondence: if a
  linear network performs a quantum computation (without
  postselection), the same linear network or a closely related one
  performs a classical computation. We use this correspondence to
  derive general no-go theorems and error bounds for quantum
  computation. For this, we also revisit the results for the classical
  case. We find it useful to explicitly separate the computing power
  of a linear network from the expressive power of the input
  preparation. This allows us to obtain constant, resource-independent
  error bounds for the general classical case, whereas our lower bound
  on the minimum error in the general quantum case remains strictly
  positive but resource-dependent.
\end{abstract}

\section{Introduction}
\label{sec:intro}

A linear optical device, such as a beam splitter, polarizer,
or interferometer, changes a classical vector of field
amplitudes according to $\vect y=S\vect x$. The quantum-mechanical
description prescribes a similar transformation of the corresponding
annihilation operators
$\hat{\vect a}_{\mathrm{out}}=S\hat{\vect a}_{\mathrm{in}}$.

For classical fields, can one perform universal computations using
only such linear transformations? This question is typically answered
in the negative, based on powerful no-go theorems as
discussed below, yet this no-answer is not completely unconditional.

At this point we must distinguish this question from the notion of
``linear computing'' in other contexts. For instance, Boolean
functions can be written as polynomials over the two-element field
$\mathbb F_2$, where $+$ means XOR and $\cdot$ denotes
AND~\cite{ODonnell2014}. Cascading XORs gives a polynomial of degree
at most one, however many gates we use. Thus, higher-order expressions
such as $y=x_1+x_2+x_1\cdot x_2$ (this one representing OR) are out of
reach. This algebraic notion of linearity differs from the linearity of
physical classical fields. When we represent Boolean values by real field levels
$0$ and $1$, we get $\operatorname{XOR}(x_1,x_2)=x_1+x_2-2x_1x_2$,
which is no longer a linear field transformation. Does this mean that
even XOR is not computable linearly? The answer here is not just a
trivial ``no''. It depends on how the bits are encoded and which input
combinations can occur, as we discuss below.

Over the years, some partial results have been collected in this
respect. In
Refs.~\cite{QianCaulfield2006,Caulfield2006COLD,Moyano2017}, certain
exact two- and three-bit gates were shown to be impossible, yet
without considering arbitrary auxiliary resources.
Refs.~\cite{Alon2004,ODonnell2014} established that exact linear
computation is only possible for functions that depend on at most one
variable. Refs.~\cite{Friedgut2002,Friedgut2021} gave estimates of the
mean-square approximation error for arbitrary functions; these can
nevertheless be exponentially small for some nontrivial functions,
meaning that approximate linear computation is not yet ruled out by
these results. We note that in these works the input bits were
assumed to be encoded independently of each other.

Independent encoding, however, is a choice, not an axiom. For
instance, in \cite{Cerf1998,Spreeuw2001,Moyano2017}, classical fields
(or just a single photon) and linear optical elements were used to
represent the full unitary group $U(2^n)$ of transformations of $n$
qubits. For instance, each input word $00\ldots0$, $00\ldots1$,
$\ldots$, $11\ldots1$ is encoded in its own separate channel. That
is, a single photon in a particular channel selects the input word. A
reversible Boolean computation then simply reroutes the channels.
Here, the encoding is no longer independent. The encoder must select a
channel using the whole input word, so joint processing of the bits
already takes place during input preparation. On the other hand, this
representation uses exponentially many modes and thus requires an exponentially large
optical network to address them.

Another line of related work concerns neural networks.
The simplest neural network -- a perceptron -- is just a linear transformation,
followed by a threshold
function~\cite{Rosenblatt1958,MinskyPapert1988}. This is another way
of computing Boolean functions -- a threshold detector assigns a
Boolean answer zero or one to every input vector.
Cover~\cite{Cover1965} counted how many such assignments can be
reproduced by a single threshold rule. His count implies that, for a
uniformly random Boolean function, the fraction of errors approaches
1/2. A threshold \textit{per se} is a nonlinear function. Therefore
this scheme is beyond our purely linear setting. However, even if a
threshold is never applied, this threshold-based result implicitly
tells us about the magnitude and the number of the errors of a purely
linear transformation. In a typical case, we can expect about half the
answers of a linear network to be not just wrong: the errors
are so large that the correct values are irrecoverable even by a
threshold device following the network.
This probably must be considered as
the strongest no-go result for classical all-linear computing.

In quantum optics, every unitary gate is linear in the state vector,
but a physically linear optical element obeys a stronger condition:
the output field operators are linear combinations of the input
operators. The resulting transformations occupy only a restricted part
of the unitary group on the multiphoton space~\cite{Moyano2017}. A
comparison of group dimensions does not, by itself, exclude a useful
logical subset except in some special cases such as dual-rail
encoding~\cite{Wu2013} (in this case, the transformation group is
$U(2n)$, much smaller than $U(2^n)$, which is required for full
quantum computation). More specific restrictions are known. For
dual-rail qubits, passive linear optics cannot deterministically turn
two independent photons into a Bell pair, already excluding a
deterministic CNOT gate~\cite{Kok2007}. Earlier no-go theorems ruled
out complete deterministic Bell measurements~\cite{Lutkenhaus1999},
even when an arbitrary number of auxiliary photons, photon counting,
and classical feed-forward were allowed. Of course, as we now know,
using those additional resources, we can indeed perform universal
computations~\cite{KLM2001,Kok2007} --- but the individual gates can
fail with a known probability. With just vacuum auxiliary modes and no
conditional dynamics, the maximum success probability for
unambiguously distinguishing four equiprobable Bell states is
$50\%$~\cite{Calsamiglia2001}. Wu, Walther, and Lidar furthermore
excluded deterministic passive single-rail quantum computation even
with auxiliary modes and photons~\cite{Wu2013}. Descamps et
al.~\cite{Descamps2026} give an argument against exact CNOT with
general passive linear optics with two modes per qubit and the same
fixed photon number in both logical states of each qubit. These no-go results,
however, concern exact transformations, leaving open the possibility
of an implementation arbitrarily close to the exact one.

 A potentially more general approach was developed in
 Refs.~\cite{Parellada2023,Parellada2026}, where invariants of
 multiphoton state transformations developed by Migda{\l} and
 co-workers~\cite{Migdal2014} were considered. Using such invariants,
 they were able to obtain quantitative restrictions on approximate and
 heralded state preparation using linear networks. Related invariants
 have been tested experimentally~\cite{Rodari2025}, and algorithms
 have also been developed to approximate desired quantum unitaries by
 transformations realizable with linear
 optics~\cite{GarciaEscartin2021}. However, these bounds have yet to be used to estimate the achievable error for universal
 computing in the general case. Most of these works also do not necessarily
 assume independent preparation of the states representing different
 qubits.

 Despite this progress, as far as we know, there is still no
 general result excluding scalable all-unitary quantum computing for
 arbitrary encoding and arbitrary auxiliary resources, assuming
 independently encoded logical inputs. Even the possibility of exact
 computation remains open in the general case, let alone the question
 of positive error bounds.

 We start with classical linear computation and
 explicitly require the independent preparation of signals
 originating from different input bits. This is a very natural
 assumption for a general logic circuit, where each bit can arrive at
 the input without knowing anything about the others. Joint encodings
 are of course also possible, but they may already contain part of the
 answer and help the linear network with its task. We find it useful
 to express this notion algebraically by introducing, for the
 classical case, the notion of additive separability of encoding.
 
 We also observe that the same linear network that realizes a
 quantum computation also realizes a classical one with the cumulants
 of the initial quantum state as the classical input signal. The
 quantum counterpart of additive separability is the
 tensor-product input encoding. This
 correspondence lets us transfer restrictions on classical linear
 computing to the quantum case.

 Using these two basic tools, we are able to revisit existing bounds
 on the errors in the classical linear setting and transfer these
 bounds to their quantum counterparts. For the classical case, our
 approach identifies where large errors can occur, with the error size
 independent of the number of linear elements or auxiliary channels.
 Transferring these classical results to the quantum case also gives a
 strictly positive error bound for universal all-linear quantum computation
 with a finite number of photons. However, in contrast to the
 classical case, our quantum bound generally
 depends on the resources, such as the number of auxiliary photons.

\section{Classical considerations}
\label{sec:class-cons}

\subsection{General setting}
\label{sec:general-setting}

Before we approach the quantum case, let us analyse the classical
setting.
For linear computation we require that our physical action 
is a linear transformation,
\begin{equation}
 \vect Y=L\vect E
 \label{eq:linear-setting}
\end{equation}
with a fixed matrix $L$. For the following argument we need no
additional restrictions, such as unitarity or positivity, on this
matrix.

We can also use some reference or pump fields, supplying
a constant output offset, giving an \emph{affine} transformation,
\begin{equation}
 \vect Y=L\vect E+\vect d.
 \label{eq:affine-setting}
\end{equation}
These two forms are generally equivalent; by adding constant auxiliary
inputs we can reduce \refeqm{eq:affine-setting} to
\refeqm{eq:linear-setting}. Below we use the affine form for convenience.

 Usually, a logical computation is described as a sequence of
gates that transform the input string of bits $x_1x_2\ldots$ into the
output string $y_1y_2\ldots$. Physically, we encode the input bits into
some physical signal $x_1x_2\ldots\to\vect E(x_1x_2\ldots)$, then
perform the required action on that physical signal
$\vect Y = \vect f(\vect E)$ and, finally, decode the result
$\vect Y \to y_1y_2\ldots$. Typically, the overall input signal
$\vect E(x_1x_2\ldots)$ is composed of separate input signals
$\vect v_j(x_j)$ from different bits $x_j$; every $\vect v_j(x_j)$ is
formed independently, without knowing anything about the other bits $x_i$, $i\ne j$.

This requirement of independent encoding is so natural that it often
goes unnoticed. It adds little to a general nonlinear computation, but
for a linear device it creates strong restrictions and becomes a
powerful tool for analysis. Of course, each channel could instead be
prepared using several input bits. Such preparation would, however,
possibly help the device to compute.
In the following subsection, we express this requirement in purely algebraic
 terms as \textit{additive separability of encoding}.

\subsection{Independence of encoding as additive separability}
\label{sec:fields}
Consider a string of $n$ input bits $x_1x_2\ldots x_n$ controlling
signal sources. The dependence of the input vector on
these bits can be written in the general form
\begin{equation}
 \begin{aligned}
 \vect E(x)={}&\vect c+\sum_{j=1}^n\vect v_j(x_j)\\
       &+\sum_{i<j}\vect v_{ij}(x_i,x_j)+\cdots\\
       &+\vect v_{1\ldots n}(x_1,\ldots,x_n).
 \end{aligned}
 \label{eq:general-input-expansion}
\end{equation}
Here $\vect v_j$, $\vect v_{ij}$, and the higher-order terms are
vector-valued contributions depending on one, two, or more bits. The
terms involving two or more bits describe joint dependence on those
bits. Preparing such a contribution requires access to their joint
values: a source that knows only $x_i$ cannot supply a contribution
depending on both $x_i$ and $x_j$.

We now assume that each source knows only its own bit $x_j$ and
prepares a vector $\vect v_j(x_j)$; $\vect v_j$ may use any number of
channels, with arbitrary amplitudes and phases, and depends only on $x_j$, independently of
$x_i$, $i\ne j$. Superposition gives
\begin{equation}
 \vect E(x)=\vect c+\sum_{j=1}^n\vect v_j(x_j),
 \label{eq:additiven}
\end{equation}
where $\vect c$ includes fixed reference fields and unused channels.
The mixed terms from \refeqm{eq:general-input-expansion} are now
absent in \refeqm{eq:additiven}. We call this encoding
\emph{additively separable}.

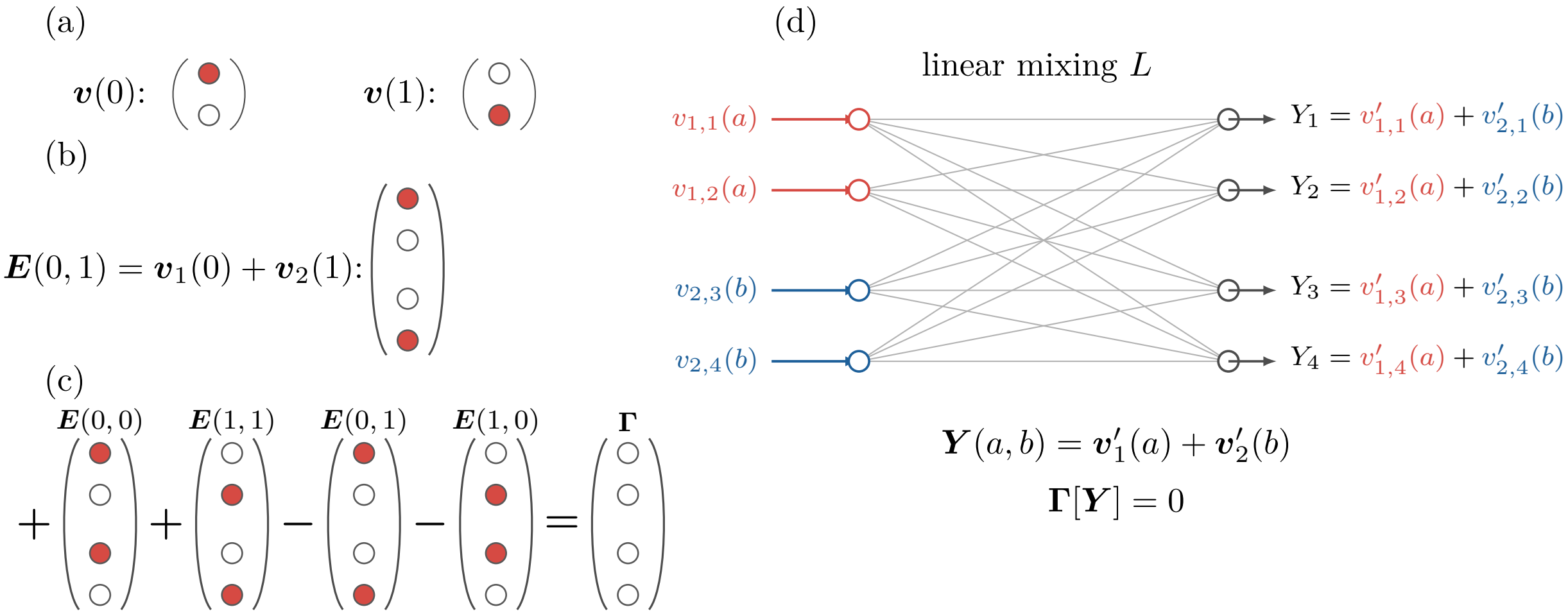
\begin{figure*}[t]
\centering
\begin{tikzpicture}[x=.68cm,y=.43cm,font=\small]
\definecolor{positive}{HTML}{D64A43}
\node[anchor=west] at (-1.05,9.4) {(a)};
\foreach \bit/\cx in {0/1.65,1/6.05} {
 \node[anchor=east] at (\cx-.75,7.7) {$\vect v(\bit)$:};
 \draw[black!70] (\cx-.32,8.55)
  .. controls (\cx-.62,8.20) and (\cx-.62,7.20) .. (\cx-.32,6.85);
 \draw[black!70] (\cx+.32,8.55)
  .. controls (\cx+.62,8.20) and (\cx+.62,7.20) .. (\cx+.32,6.85);
 \foreach \rail in {0,1} {
  \ifnum\rail=\bit \def\circlefill{positive}\else\def\circlefill{white}\fi
  \draw[fill=\circlefill,draw=black!65,line width=.5pt]
    (\cx,8.2-\rail) circle[radius=.105cm];
 }
}
\node[anchor=west] at (-1.05,6.2) {(b)};
\begin{scope}[xshift=4.5mm]
\node[anchor=east,align=right] at (3.53,3.5) {$\vect E(0,1)=\vect v_1(0)+\vect v_2(1)$:};
\draw[black!70,line width=.6pt] (3.68,5.55)
 .. controls (3.38,4.95) and (3.38,2.05) .. (3.68,1.45);
\draw[black!70,line width=.6pt] (4.32,5.55)
 .. controls (4.62,4.95) and (4.62,2.05) .. (4.32,1.45);
\foreach \row/\value in {0/1,1/0,2/0,3/1} {
 \pgfmathsetmacro{\rowgap}{ifthenelse(\row<2,.2,-.2)}
 \ifnum\value=1 \def\circlefill{positive}\else\def\circlefill{white}\fi
 \draw[fill=\circlefill,draw=black!65,line width=.5pt]
  (4,5-\row+\rowgap) circle[radius=.105cm];
}
\end{scope}
\begin{scope}[shift={(0,-1.1)}]
 \node[anchor=west] at (-1.05,1.9) {(c)};
 \foreach \j/\name in {0/{\vect E(0,0)},2/{\vect E(1,1)},4/{\vect E(0,1)},6/{\vect E(1,0)},8/{\vect\Gamma}} {
  \node[font=\scriptsize] at (\j,.95) {$\name$};
  \draw[black!70,line width=.6pt] (\j-.32,.55)
   ..controls (\j-.62,-.05) and (\j-.62,-2.95)..(\j-.32,-3.55);
  \draw[black!70,line width=.6pt] (\j+.32,.55)
   ..controls (\j+.62,-.05) and (\j+.62,-2.95)..(\j+.32,-3.55);
 }
 \foreach \j/\symbol in {-1/+,1/+,3/-,5/-,7/=}
  {\node[font=\large] at (\j,-1.5) {$\boldsymbol{\symbol}$};}
 \foreach \row/\vals in {0/{1,0,1,0,0},1/{0,1,0,1,0},2/{1,0,0,1,0},3/{0,1,1,0,0}} {
  \pgfmathsetmacro{\rowgap}{ifthenelse(\row<2,.2,-.2)}
  \foreach \value [count=\col from 0] in \vals {
   \ifnum\value=1 \def\circlefill{positive}\else\def\circlefill{white}\fi
   \draw[fill=\circlefill,draw=black!65,line width=.5pt]
    (2*\col,-\row+\rowgap) circle[radius=.105cm];
  }
 }
\end{scope}
\definecolor{fieldblue}{RGB}{30,96,154}
\node[anchor=west] at (10.0,9.4) {(d)};
\node at (14.2,8.35) {linear mixing $L$};
\foreach \i/\yy in {1/7.1,2/5.4,3/3.0,4/1.3} {
 \coordinate (linin\i) at (11.5,\yy);
 \coordinate (linout\i) at (17.1,\yy);
}
\foreach \i in {1,2,3,4} {
 \foreach \j in {1,2,3,4} {
  \draw[black!30,line width=.4pt] (linin\i)--(linout\j);
 }
}
\foreach \i/\name/\col in {1/{v_{1,1}(a)}/positive,2/{v_{1,2}(a)}/positive,3/{v_{2,3}(b)}/fieldblue,4/{v_{2,4}(b)}/fieldblue} {
 \draw[\col,-{Latex[length=1.4mm]},line width=.75pt]
   ([xshift=-9mm]linin\i)--(linin\i);
 \node[anchor=east,text=\col,font=\scriptsize]
   at ([xshift=-9mm]linin\i) {$\name$};
 \filldraw[fill=white,draw=\col,line width=.7pt]
   (linin\i) circle[radius=.105cm];
}
\foreach \i in {1,2,3,4} {
 \filldraw[fill=white,draw=black!70,line width=.7pt]
   (linout\i) circle[radius=.105cm];
 \draw[-{Latex[length=1.4mm]},black!70,line width=.7pt]
   (linout\i)--([xshift=5mm]linout\i);
 \node[anchor=west,font=\scriptsize]
   at ([xshift=5mm]linout\i)
   {$Y_{\i}=\textcolor{positive}{v'_{1,\i}(a)}+
                 \textcolor{fieldblue}{v'_{2,\i}(b)}$};
}
\node[align=center] at (15.4,-1.4)
 {$\vect Y(a,b)=\vect v'_1(a)+\vect v'_2(b)$\\[5pt]
  $\vect\Gamma[\vect Y]=0$};
\end{tikzpicture}
\caption{Which-way encoding and additive separability. (a) The
  single-bit which-way code. (b) Concatenating the two one-bit vectors
  $\vect E(0)$ and $\vect E(1)$ gives the two-bit vector
  $\vect E(0,1)$. (c) The four concatenated vectors form an
  additively separable code with additivity defect $\vect\Gamma=0$.
  They thus span a three-dimensional subspace of the four-dimensional
  channel space. (d) A linear network $L$ mixes all channels, but the
  encoding remains additively separable and its additivity defect
  remains zero.}
\label{fig:whichway}
\end{figure*}

Additive separability is remarkably robust. Any separate
change of the local vectors,
$\vect v_j(x_j)\mapsto\vect f_j(\vect v_j(x_j))$, preserves the form
of \refeqm{eq:additiven} and thus the additive separability even when $\vect f_j$ is a
nonlinear transformation. 
Additive separability survives also an arbitrary linear transformation
$L$. Indeed, substitution of the additive encoding into
\refeqm{eq:affine-setting} also gives a sum of separate bit
contributions,
\begin{equation}
  \label{eq:linear-action}
  \vect Y(x)=(L\vect c+\vect d)+\sum_jL\vect v_j(x_j).
\end{equation}
The channel amplitudes change, but the additive separability remains;
Fig.~\ref{fig:whichway}(d) illustrates this point.

For example, an ordinary electronic bit can be represented by two
potentials, $v_j(0)=U_0$ and $v_j(1)=U_1$, in its own channel.
Placing such signals in separate channels gives
\refeqm{eq:additiven} directly.

An optical example is the which-way code of
Fig.~\ref{fig:whichway}(a): a single bit activates either of two
channels (which can be a photon in one of two separate waveguides or
polarization states). For two
bits $a,b$, concatenating the single-bit vectors gives the two-bit
 vector shown in Fig.~\ref{fig:whichway}(b,c). In the notation of
\refeqm{eq:additiven}, this is expressed as
\begin{equation}
 \vect E(a,b)=\vect c+\vect v_1(a)+\vect v_2(b),
 \label{eq:additive}
\end{equation}
with $\vect c=0$ and
\begin{subequations}
 \label{eq:whichwaycodes}
 \begin{align}
  \vect v_1(0)&=(1,0,0,0)^{\mathsf T},\quad
  \vect v_1(1)=(0,1,0,0)^{\mathsf T},
  \label{eq:ucode}\\
  \vect v_2(0)&=(0,0,1,0)^{\mathsf T},\quad
  \vect v_2(1)=(0,0,0,1)^{\mathsf T}.
  \label{eq:vcode}
 \end{align}
\end{subequations}

Constructions similar to those introduced above appear in entirely
different contexts, for example in extensions of linear regression for
fitting data~\cite{Hastie1986}. The independence of preparation behind
additive separability also recalls product states in probability
theory~\cite{ODonnell2014}. However, additive separability is not
fully equivalent to product states. Statistically independent bits
have a factorized distribution, $p(a,b)=p_A(a)p_B(b)$, and thus form a
classical product state. They can nevertheless be given a joint,
nonadditive code. For example, $\vect E(a,b)=(a,b,ab)^{\mathsf T}$
contains a channel whose amplitude already represents AND. Preparing
this channel requires joint processing, even if the bits themselves
are statistically independent. Conversely, statistically dependent
bits can still be encoded additively.

Even if the bits are statistically independent and the encoding is
additively separable, the physical carriers can still be statistically dependent and hence
fail to form a product state. An example
is a signal with shared noise: consider two fields, $z_A=a+\xi$ and
$z_B=b+\xi$, where the same random variable $\xi$ takes values $\pm1$
with equal probabilities, independently of the bits. Their mean-field
code is simply
$\vect E(a,b)=(\mean{z_A},\mean{z_B})^{\mathsf T}=(a,b)^{\mathsf T}$,
which is additively separable. The covariance of the two fields is nevertheless one:
the carriers share the same noise and do not form a product state,
even at fixed $a,b$.
The next subsection gives a similar example: a
linear network can introduce correlations between the channels while
preserving additive separability.

The notion of additive separability offers the advantage of being
purely algebraic: it is a property of the vectors themselves. We
can establish its preservation under linear transformations and derive
the resulting classical error bounds without introducing a statistical
description.
There is also a direct relation to the Fourier--Walsh expansion
for functions on binary inputs. An additively separable code
contains only the constant and one-bit parity terms~\cite{ODonnell2014}.
This connection is useful because
this property was used to obtain mean-square approximation results for
Boolean functions, including the Friedgut--Kalai--Naor theorem and its
extensions~\cite{Friedgut2002,Friedgut2021,Jendrej2015}.

\subsection{Additivity defect for two bits}
We now would like to develop a suitable test telling us if our
encoding is additively separable, first focusing on just two bits and
then extending it to larger inputs. For two bits, we consider the difference
\begin{equation}
 \vect \Gamma[\vect E]=\vect E(0,0)+\vect E(1,1)-\vect E(0,1)-\vect
 E(1,0).
 \label{eq:gamma}
\end{equation}
This vector has the same number of components as $\vect E$. We call
it the \textit{additivity defect} (see Fig.~\ref{fig:whichway}). As one can immediately see
 by direct substitution of \refeqm{eq:additive},
\begin{equation}
  \label{eq:gamma=0}
  \vect \Gamma[\vect E]=0,
\end{equation}
that is, the additivity defect of an additively separable encoding is zero.
For two bits, the converse also holds: $\vect\Gamma[\vect E]=0$
is equivalent to additive separability.
For a scalar encoding $E(a,b)\in\{0,1\}$, $\Gamma[E]$ is a scalar,
and $\Gamma[E]/4$ gives the coefficient of the joint two-bit parity
term $(-1)^{a+b}$ in the Fourier--Walsh expansion~\cite{ODonnell2014}.

\label{sec:preservation}
The preservation of additive separability discussed above can now be
expressed through the additivity defect. Suppose the complete device, including
the chosen output ports, acts as
\begin{equation}
 \vect Y(a,b)=L\vect E(a,b)+\vect d,
 \label{eq:affine}
\end{equation}
where $L$ and $\vect d$ are fixed for the four inputs. Applying \refeqm{eq:gamma} gives
\begin{equation}
 \vect\Gamma[\vect Y]=L\vect\Gamma[\vect E].
 \label{eq:preserve}
\end{equation}
A zero additivity defect therefore remains zero.

Here we once more remark on the difference between additive separability and
product states. The output channels can become statistically
correlated even when the encoding remains additively separable. For
example, let independent, uniformly distributed bits prepare
$x_1=(-1)^a$ and $x_2=2(-1)^b$. A balanced beam splitter gives
\begin{equation}
 y_1=\frac{x_1+x_2}{\sqrt2},\qquad
 y_2=\frac{x_1-x_2}{\sqrt2}.
 \label{eq:classicalsplitter}
\end{equation}
All fields have zero mean, but
\begin{equation}
 \mean{x_1x_2}=0,\qquad
 \mean{y_1y_2}=\frac{1-4}{2}=-\frac32.
 \label{eq:classicalcorrelation}
\end{equation}
The outputs are correlated, although each remains a sum of a function
of $a$ and a function of $b$, with $\Gamma[y_i]=0$.

\subsection{Two-bit gates and their errors}
\label{sec:two-bit-errors}

In this subsection we define the errors for two-bit gates in terms of
the distance 
\begin{equation}
  D=\norm{\vect F_1-\vect F_0},\label{eq:output-code-distance}
\end{equation}
between the correct output vectors $\vect F_0$ and $\vect F_1$. We also
obtain some information about the directions of the errors with respect
to the vector $\vect F_1-\vect F_0$. Our argument applies to an arbitrary linear or affine mapping
$L$, in particular, for any number of additional, auxiliary resources,
assuming an additively separable encoding.
We start
with one particularly important example, the XOR gate, and generalize this
argument to arbitrary gates. 

\subsubsection{XOR: a representative example}
\label{sec:example}

\begin{table*}[!t]
\centering
\small
\caption{Summary of two-bit Boolean function classes and their error
  bounds for an additively separable encoding as given by
  \refeqm{eq:bf4}. The number in parentheses counts the distinct
  functions in each class. $D$ is the distance between the output
  vectors for logical zero and one. $\mathcal F$ is the magnitude of
  the additivity defect. These lower bounds apply to the largest error
  $\epsilon$ and to the mean error $\bar \epsilon$ over the four input
  words.}
\label{tab:two-bit-errors}
\begin{tabular}{@{}llcc@{}}
\toprule
Type & Boolean table & $\mathcal F$ & Error bound ($\epsilon,\bar \epsilon$) \\
\midrule
Trivial (6 functions) & Constant, one input bit, or its complement &
                                                                     $0$
                                    & $0$ \\
AND-like (8 functions) & Exactly one $1$ or one $0$ among the outputs
                     & $1$ & $D/4$ \\
XOR-like (2 functions) & XOR or XNOR & $2$ & $D/2$ \\
\bottomrule
\end{tabular}
\end{table*}

Let us denote by $\vect F_0$ and $\vect F_1$ the correct, errorless
vectors that encode logical zero and one at the output. The ideal XOR
response is thus $\vect F(a,b)=\vect F_{a\oplus b}$. The ideal
responses to $00$ and $11$ are both $\vect F_0$, while those to $01$
and $10$ are both $\vect F_1$. Substituting this into the definition
of $\vect \Gamma$ in \refeqm{eq:gamma}, we get:
\begin{equation}
 \vect\Gamma_\mathrm{XOR}[\vect F]=2(\vect F_0-\vect F_1).
 \label{eq:xorgamma}
\end{equation}
In contrast, if we have an additively separable encoding at the input,
a linear or affine device preserves $\vect\Gamma[\vect Y]=0$ by
\refeqm{eq:preserve}, so $ \vect\Gamma_\mathrm{XOR}$ in
\refeqm{eq:xorgamma} cannot be achieved, and thus the output of any
linear network realizing XOR  cannot be
errorless.

Before we draw general conclusions about the errors which unavoidably
arise, let's look at one specific linear network example. It is easy
to see that our four two-bit input vectors span a space of at most
three dimensions because of the constraint $\vect \Gamma=0$. For
instance, in the which-way example \reffig{fig:whichway} we have four
vectors lying, because of this constraint, in a three-dimensional
space, whereas the scalar encoding mentioned above gives only a
two-dimensional space. For the encoding with three dimensions, such as
which-way encoding, we can construct a linear device whose output
$\vect Y(a,b)$ is exact on three of the four input words:
\begin{equation}
 \vect Y(a,b)=\vect F(a,b),\qquad ab\in\{00,01,10\}.
 \label{eq:threecorrect}
\end{equation}
The three outputs already fix the
fourth because of the constraint $\vect\Gamma[\vect Y]=0$:
\begin{equation}
 \begin{aligned}
 \vect Y(1,1)
 &=\vect Y(0,1)+\vect Y(1,0)-\vect Y(0,0)\\
 &=2\vect F_1-\vect F_0.
 \end{aligned}
 \label{eq:threeinputfit}
\end{equation}
The error at $11$ is $2(\vect F_1-\vect F_0)$, which is exactly
$-\vect\Gamma_{\rm XOR}[\vect F]$ from \refeqm{eq:xorgamma} with
magnitude $2D$, where
\begin{equation}
  \label{eq:D}
  D = \norm{\vect F_1-\vect F_0}.
\end{equation}
The mean error over the four words is therefore $D/2$. In this case,
the entire error occurs on a single input word. This particular
situation is illustrated in Fig.~\ref{fig:picture}(a). This example
illustrates further the role of correlations between the input bits. If $11$
never occurs at the input, the network constructed above is
exact.

\subsubsection{Error bounds for arbitrary two-bit gates}
\label{sec:gen-two-bits}

In the previous subsection, we considered one particular gate, XOR,
and one particular realization of it. Now we generalize to an arbitrary
two-bit gate and ask how small the errors
can be if we are free to distribute them over all four inputs.

For any correct
response $\vect F$, let $\vect e_F(a,b)=\vect Y(a,b)-\vect F(a,b)$ be
the error vector. Since $\vect\Gamma[\vect Y]=0$,
\begin{equation}
 \begin{aligned}
 \vect\Gamma[\vect e_F]
 &=\vect e_F(0,0)+\vect e_F(1,1)\\
 &\quad-\vect e_F(0,1)-\vect e_F(1,0)\\
 &=-\vect\Gamma[\vect F].
 \end{aligned}
 \label{eq:two-bit-error-identity}
\end{equation}

Denoting the actual error for inputs $a,b$ by
$\epsilon(a,b)=\norm{\vect e_F(a,b)}$, we can introduce the average error
over the four words $ab$: 
\begin{equation}
  \label{eq:bar-epsilon}
  \bar\epsilon=\tfrac14\sum_{a,b}\epsilon(a,b)
\end{equation}
and the
maximal error over all four words $ab$:
\begin{equation}
  \label{eq:epsilon}
  \epsilon=\max_{a,b}\epsilon(a,b).
\end{equation}
Applying the triangle inequality to the definition of $\vect \Gamma$
and using the fact that the largest error is at least the mean, we
obtain:
 \begin{equation}
\epsilon\ge\bar\epsilon\ge \frac14\norm{\vect\Gamma[\vect F]}.
\label{eq:two-maxbound}
\end{equation}
These estimates hold for any fixed norm; in this section we assume the
Euclidean norm, but will use other norms in the quantum case.

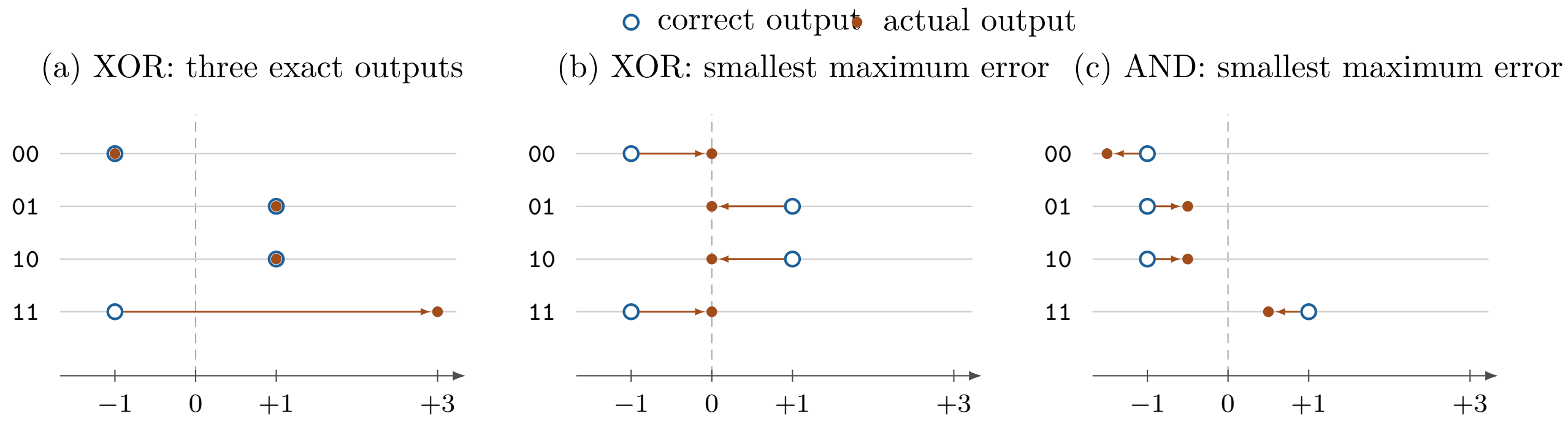
\begin{figure*}[t]
\centering
\begin{tikzpicture}[x=.87cm,y=.72cm,font=\small,>=Latex]
\definecolor{idealfield}{RGB}{30,96,154}
\definecolor{actualfield}{RGB}{161,77,26}
\draw[idealfield,line width=.8pt] (5.4,5.65) circle[radius=2.2pt];
\node[anchor=west] at (5.57,5.65) {correct output};
\fill[actualfield] (8.2,5.65) circle[radius=1.65pt];
\node[anchor=west] at (8.37,5.65) {actual output};

\foreach \offset/\heading/\responses in {
  0/{(a) XOR: three exact outputs}/{00/-1/-1,01/1/1,10/1/1,11/-1/3},
  6.4/{(b) XOR: smallest maximum error}/{00/-1/0,01/1/0,10/1/0,11/-1/0},
  12.8/{(c) AND: smallest maximum error}/{00/-1/-1.5,01/-1/-.5,10/-1/-.5,11/1/.5}} {
  \begin{scope}[shift={(\offset,0)}]
  \node[anchor=west] at (-2.08,4.95) {\heading};
  \draw[black!33,densely dashed] (0,.35)--(0,4.27);
  \foreach \word/\ideal/\actual [count=\i] in \responses {
    \pgfmathsetmacro{\row}{4.47-.79*\i}
    \draw[black!20] (-1.68,\row)--(3.23,\row);
    \node[anchor=east,font=\scriptsize] at (-1.78,\row) {\texttt{\word}};
    \ifdim\ideal pt=\actual pt
    \else
      \draw[actualfield,line width=.55pt,-{Latex[length=1.1mm]},
        shorten <=2.6pt,shorten >=2pt] (\ideal,\row)--(\actual,\row);
    \fi
    \draw[idealfield,fill=white,line width=.8pt]
      (\ideal,\row) circle[radius=2.2pt];
    \fill[actualfield] (\actual,\row) circle[radius=1.65pt];
  }
  \draw[-{Latex[length=1.4mm]},black!70] (-1.68,.35)--(3.35,.35);
  \foreach \tick/\val in {-1/{-1},0/0,1/{+1},3/{+3}} {
    \draw[black!70] (\tick,.26)--(\tick,.44);
    \node[below,font=\scriptsize] at (\tick,.25) {$\val$};
  }
  \end{scope}
}
\end{tikzpicture}
\caption{Two-bit gates with scalar code levels $-1$ and $+1$ for
logical zero and one. Each row shows one input word. The arrows
point from the correct output to the actual output.
(a) An XOR response exact on $00$, $01$, and $10$ puts all the error
on $11$. (b) The smallest maximum Euclidean error for XOR is
attained at the code midpoint, which is the same for all four
words. (c) The optimal AND response has an output error of $D/4$
on every word and the midpoint threshold still separates the
logical answers.}
\label{fig:picture}
\end{figure*}

For the XOR example above, \refeqm{eq:xorgamma} and
\refeqm{eq:two-maxbound} indeed give the lower bound of $D/2$ on the
mean error $\bar \epsilon$, but the largest error in that example is
still larger than the bound in \refeqm{eq:two-maxbound}. We can
attain $\epsilon=D/2$ with a constant response that sets the output on
each word to the midpoint of the two vectors:
\begin{equation}
 \vect Y_*(a,b)=\tfrac12(\vect F_0+\vect F_1).
 \label{eq:midpointresponse}
\end{equation}

Each error then has magnitude $D/2$ in this case. This situation is
illustrated in Fig.~\ref{fig:picture}(b). As one can see, in this case
the minimal error forces the output to lie exactly between $\vect F_0$
and $\vect F_1$. Does this hold generally for XOR? It is easy to see
that the answer is positive: if we assume a Euclidean norm, every
response attaining that maximum must lie at the midpoint between
$\vect F_0$ and $\vect F_1$. Indeed, to obtain $2D$ in
\refeqm{eq:two-bit-error-identity} as imposed by \refeqm{eq:xorgamma},
assuming at the same time the minimal norm $D/2$ in
\refeqm{eq:two-maxbound} for each of the four error vectors
$\pm\vect e_F(a,b)$, they must all have length $D/2$ and point along
the same direction $\vect F_1-\vect F_0$.
Analogous reasoning applies to the other two words, so all
four output vectors lie at the midpoint [see
Fig.~\ref{fig:picture}(b)]. A similar construction applies to XNOR. We
call these two gates \textit{XOR-like gates}.

In contrast, for the AND gate, only the word $11$ gives a one, so the
additivity defect is
\begin{equation}
  \label{eq:gamma-and}
  \vect \Gamma_\mathrm{AND} = \vect F_1-\vect F_0,
\end{equation}
which is half the value for XOR. Therefore, the bound in
\refeqm{eq:two-maxbound} is also half as large, $D/4$. Can we
attain this bound? The affine response
\begin{equation}
 \vect Y(a,b)=\vect F_0+(\vect F_1-\vect F_0)
                  \left(\frac{a+b}{2}-\frac14\right)
 \label{eq:and-optimal-affine}
\end{equation}
does so on every word and is illustrated in Fig.~\ref{fig:picture}(c).
The same argument applies to other functions similar to AND.
We call them \textit{AND-like gates}.

Finally, for some gates which we call \textit{trivial gates}, we can
deliver an exact, errorless output. For all these cases we introduce a
factor $\mathcal F$  which then takes values $0$, $1$ and $2$ for
trivial, AND-like and XOR-like gates. With this denotation, the error
bound  in \refeqm{eq:two-maxbound} for all two-bit gates becomes
$\epsilon\ge\bar\epsilon\ge \mathcal F D/4$,
as summarized in Table~\ref{tab:two-bit-errors}.

We note that the result presented in Table~\ref{tab:two-bit-errors}
for two-bit gates is general in the sense that it is valid for all
linear or affine mappings $L$ and all additively separable input
encodings, independently of the additional resources such as auxiliary
channels. In the next subsection we generalize this result to an
arbitrary number of bits.

\subsection{Generalization to an arbitrary number of input bits}
\label{sec:manyinputs}
\begin{figure}[t]
\centering
\begin{tikzpicture}[x=1cm,y=1cm,font=\small,>=Latex]
\definecolor{lowerface}{RGB}{30,96,154}
\definecolor{upperface}{RGB}{161,77,26}
\foreach \a/\b in {0/0,1/0,0/1,1/1}{
  \draw[black!45,densely dashed] ({3.8*\a+1.6*\b},{1.15*\b})
    -- ++(0,2.35);
}
\foreach \c/\col/\name in {0/lowerface/XOR-like,1/upperface/AND-like}{
  \begin{scope}[yshift=\c*2.35cm]
    \draw[draw=\col,fill=\col!7,line width=.85pt]
      (0,0)--(3.8,0)--(5.4,1.15)--(1.6,1.15)--cycle;
    \node[text=\col] at (2.7,.57) {\name\ face, $c=\c$};
    \foreach \a/\b/\pos in {0/0/below,1/0/below,0/1/above,1/1/above}{
      \pgfmathtruncatemacro{\answer}{(1-\c)*mod(\a+\b,2)+\c*\a*\b}
      \node[draw=\col,fill=white,rounded corners=2pt,
        inner sep=2pt,font=\scriptsize]
        at ({3.8*\a+1.6*\b},{1.15*\b}) {out: \answer};
      \node[\pos=6pt,font=\scriptsize,fill=white,inner sep=1pt]
        at ({3.8*\a+1.6*\b},{1.15*\b}) {in: $abc=\mathsf{\a\b\c}$};
    }
  \end{scope}
}
\begin{scope}[shift={(-1.27,.75)},semithick,font=\scriptsize]
  \draw[->] (0,0)--(.77,0) node[right] {$a$};
  \draw[->] (0,0)--(.44,.31625) node[above right,inner sep=1pt] {$b$};
  \draw[->] (0,0)--(0,.8) node[above] {$c$};
\end{scope}
\end{tikzpicture}
\caption{Boolean faces. Exemplary XOR-like and AND-like faces of one
  three-bit Boolean function are shown. Each vertex pairs its input
  word $abc$ with the corresponding value of the selected output bit.
  Fixing $c=0$ gives XOR of $a,b$. Fixing $c=1$ gives AND of the same
  pair.}
\label{fig:xor-face}
\end{figure}
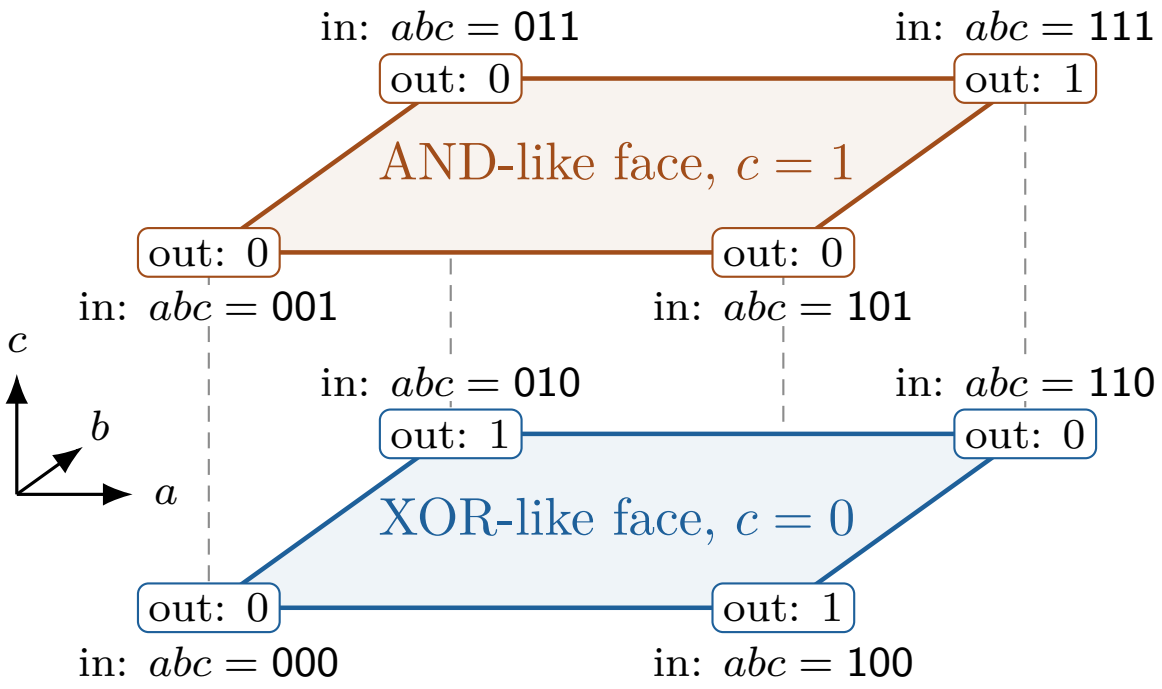

To extend the same test to any number of input bits, let us introduce
a \textit{Boolean face}: choose two arbitrary input bits and one
arbitrary output bit, and vary the input bits, keeping all other input
bits fixed (see Fig.~\ref{fig:xor-face}). The relation between the two
input bits and the output bit is one of 16 Boolean functions of two
variables. We classify them according to the classes listed in
Table~\ref{tab:two-bit-errors}: \textit{trivial faces},
\textit{XOR-like faces} and \textit{AND-like faces}.

If we denote the remaining fixed bits by $z$ and use
$\vect E^{ij}_{ab}(z)$ for the vector with $x_i=a$ and $x_j=b$ (here
$x_i$ and $x_j$ are our unfixed input bits), we can define the
additivity defects
\begin{align}
 \vect\Gamma_{ij}[\vect E](z)={}&\vect E^{ij}_{00}(z)+\vect E^{ij}_{11}(z)\nonumber\\
 &-\vect E^{ij}_{01}(z)-\vect E^{ij}_{10}(z),
 \label{eq:manygamma}
\end{align}
and organize them in a symmetric \textit{additivity defect matrix}
$\mathcal G=(\vect\Gamma_{ij})$. It is a zero-diagonal matrix with
each off-diagonal entry being a vector-valued function of $z$ (the bits
outside its pair). Additive separability is equivalent to the
additivity defect matrix vanishing:
\begin{equation}
  \label{eq:mathcal-G=0}
  \mathcal G=0.
\end{equation}
The proof is in Appendix~\ref{app:manyinputs}.
 
Furthermore, a fixed linear device with the matrix $L$ obeys
\refeqm{eq:preserve} for every pair and every fixed assignment of the
remaining bits. In particular, every zero $\vect\Gamma_{ij}$ stays zero.
Thus we obtain the following lemma:
\begin{lemma}[Preservation of additive separability]
\label{thm:preservation}
An additively separable encoding of any number of input bits remains
additively separable under any fixed linear or affine transformation.
\end{lemma}

To obtain the error bounds on the computation, which follow from this
theorem, we can proceed in exactly the same way as for the two-bit
gates, by considering Boolean faces. Indeed, if we select the
particular Boolean face with input bits $i,j$ (and some output bit
$l$), the Boolean response on that face is a two-bit function in one
of the three classes in Table~\ref{tab:two-bit-errors}. The two-bit
argument applies to any gate on the chosen face, so we obtain
\refeqm{eq:two-maxbound} with $\vect \Gamma_{ij}$ in place of
$\vect \Gamma$. This is valid for every particular Boolean face. This
brings us to the following theorem:

\begin{theorem}[Output errors on Boolean faces]
\label{thm:classical-field-error}
Consider an arbitrary linear or affine device acting on an additively
separable input encoding. For one Boolean output bit, use $D$ for
the distance between its two ideal vectors for zero and one. On
\emph{every} AND-like face the mean and largest errors, $\bar\epsilon$
and $\epsilon$, are at least $D/4$. On \emph{every} XOR-like face both
errors are at least $D/2$.
\end{theorem}

In other words,
for any Boolean face we have
\begin{equation}
  \label{eq:bf4}
  \epsilon\ge\bar\epsilon\ge \mathcal F D/4.
\end{equation}
where $\mathcal F$ is given in Table~\ref{tab:two-bit-errors} and
$\epsilon$ and $\bar\epsilon$ are given by \refeqm{eq:epsilon} and
\refeqm{eq:bar-epsilon}. In particular, at least one of the outputs of
every face has an error at least as large as $\epsilon$.

We will call a Boolean function trivial if all its Boolean faces are
trivial and nontrivial otherwise. Under the assumptions of
Theorem~\ref{thm:classical-field-error}, no nontrivial Boolean
function can be computed exactly.

These bounds describe errors in the vectors themselves. Can such
errors be corrected at readout, for instance, with a threshold
decoder? It should recover every answer if all output errors are
strictly less than $D/2$ in the Euclidean norm. As we see in
\reffig{fig:picture}, this recovers the correct answers in the AND
example. Our previous argument shows that the same is possible on any
AND-like face. On the other hand, on an XOR-like face at the smallest
possible maximum error of $D/2$, the midpoint result from
Section~\ref{sec:gen-two-bits} gives identical vectors for the two
answers, so we cannot recover the answers in this case even using a
threshold device. This consideration offers another perspective on the
related result obtained by Cover~\cite{Cover1965}, who shows that even
the best such threshold typically misclassifies nearly half the inputs
of a uniformly random truth table. If we calculate the fraction of
XOR-like faces (2/16) for a uniformly random truth table and 1/4 for
the minimum fraction of unrecoverable errors per XOR-like face, we
find that our Theorem~\ref{thm:classical-field-error} gives only 1/32
instead of Cover's 1/2. This is because the numbers in
Theorem~\ref{thm:classical-field-error} are always achievable for any
particular face if we optimize the linear network for this particular
face, whereas the errors for other faces will be, as a rule, larger.

We can consider the same impossibility question from
a completely different angle by counting dimensions of our linear problem explicitly.
Suppose a device computes some function $G$
\textit{exactly} using a linear operator $L_G$; can we (keeping the
encoding) replace $L_G$ with $L_{G'}$ to compute another function
$G'$? We are interested in the case where the answers of $G$ and $G'$
differ on just one or a few input words.
For example, let us consider a trivial two-bit gate which returns the
vector for zero on all inputs of the two-bit which-way code. Now
change the ideal answer at $11$ to one. The three unchanged outputs
still fix the fourth through \refeqm{eq:threeinputfit}: the device
still gives the vector for zero for the input $11$, so the error
is $D$. This is because the space of our additively separable vectors
for two bits is already too small to represent all the gates. The same
reasoning extends to a fixed additively separable code for more input
bits, as Lemma~\ref{thm:nearby-computations} in
Appendix~\ref{app:nearby-computations} shows.
This dimension counting argument prepares us for the more general
bound in the next section, where we consider what can be achieved if we
allow arbitrary encodings, whether additively separable or not.

\subsection{Linear computation with encodings that are not additively separable}
\label{sec:rank}
We have so far considered independent, additively separable
encodings. Let us now relax this condition and ask whether a
joint input code can avoid the restriction. Such a code allows
the vector prepared for one bit to depend on other bits as well.

An intuitive argument suggests that moving to nonadditive encodings
may come at an exponential resource cost: indeed, we might first
supply features depending on pairs of bits. Computations involving a
third bit may then need information about triples, followed by
features for four bits and larger groups. There are $\binom n2$ pairs,
$\binom n3$ triples, and $2^n-1$ nonempty subsets altogether. If
separate features were needed for all these groups, we would expect an
exponential number of vector coordinates.

The Fourier--Walsh expansion makes the role of these features more
explicit. A feature depending on at most $k$ bits has no
Fourier--Walsh terms involving more than $k$ bits. For example, a
feature of $x_1,x_2$ can contain only the constant term and the signed
parities $\chi_1$, $\chi_2$, and $\chi_1\chi_2$, where
$\chi_j=(-1)^{x_j}$. Even combining features for all three pairs
cannot produce $\chi_1\chi_2\chi_3$, since linear mixing cannot create
a missing Fourier--Walsh component.

As a resource count, both of the arguments above are heuristic.
Nevertheless, we can make the resource argument precise by counting
independent output vectors for a family of computations. We keep one
common input encoding and allow each computation to use its own linear
device and constant offset. For each input word, gather the full 
vectors returned by all these devices into one vector, with an extra
constant coordinate. If the common input code has $d$ scalar
coordinates, these combined output vectors span at most $d+1$
dimensions, because they all come from the same $d$ input coordinates
and a fixed offset.

Consider now the computations of all subset parities. For three bits
these are a constant, $a,b,c$, their three pairwise XORs, and the XOR
of all three. Each has a short ordinary circuit. The ideal combined
output vectors span $2^n$ dimensions. As Appendix~\ref{app:rank}
shows, each nonconstant parity contributes an independent direction
in its own output block, and the constant coordinate supplies the
last direction. Exact computation therefore requires $d+1\ge2^n$.
The appendix also shows that $d+1\ge(1-\varepsilon^2)2^n$ if the
rms error of each task is at most $\varepsilon$ times half
the distance between its two ideal output vectors, with
$0\le\varepsilon<1$.

With exponentially many channels, linear logic can work as in the
mode-encoding construction~\cite{Cerf1998,Spreeuw2001,Moyano2017}: assign one
channel to each possible input word. Only the channel labelled by the
actual input word is active; for example, input 010 activates channel
010. Any reversible Boolean computation then becomes a permutation
of these channels, implemented by a linear optical network. For $n$
bits, this requires $2^n$ channels.

We can therefore state the resource count as a lemma.
\begin{lemma}[A fixed code for universal Boolean computation]
\label{thm:universal-code}
For $n\ge2$, a fixed input code supporting every Boolean answer
exactly by linear or affine transformations is nonadditive and
requires at least $2^n-1$ coordinates. 
\end{lemma}
The parity count above proves necessity. The one-channel-per-word code
mentioned above gives an example with the total dimension
$2^n$. 

\section{Quantum considerations}
\label{sec:quant-cons}

Our goal here is to transfer the classical errors obtained in the
previous section to the quantum case. Instead of classical fields, we
now consider the standard annihilation operators, forming the
operator-vector $\hat {\vect a}$. For passive linear optics, the mode
operators transform as
\begin{equation}
 \hat{\vect a}_{\rm out}=S\hat{\vect a}_{\rm in},
 \label{eq:mode}
\end{equation}
with a fixed unitary mode matrix $S$.

We start from independently prepared logical inputs, as in the
classical circuit setting. For two bits $a,b$, we prepare
the input state as
\begin{equation}
 \rho_{\rm in}(a,b)=\rho_A(a)\otimes\rho_B(b)\otimes\rho_{\rm aux}.
 \label{eq:productinput}
\end{equation}
We call this a \emph{tensor-product input encoding}. Each input bit
sets the state of its own group of modes, and the groups are disjoint.
The auxiliary state $\rho_{\rm aux}$ is fixed and prepared on separate
modes.
For $n$ bits, the first two factors are replaced by
$\bigotimes_{j=1}^n\rho_j(x_j)$.

We note that the product state does not survive the propagation
through the linear network. The linear network can mix the modes, so
an output mode can carry contributions from several input bits. In
particular, it may be entangled. A traditional example is the Fock state of two
photons $\ket{11}$ which is transformed into an entangled state
$\ket{20} + \ket{02}$ by a
beam splitter.

Nevertheless, the connection of the tensor-product input encoding to
classical additive separability is already visible in the mean field.
Indeed, the mean $\vect\alpha=\mean{\hat{\vect a}}$ is a classical
vector. Taking the mean in \refeqm{eq:mode} gives
\begin{equation}
 \vect\alpha_{\rm out}=S\vect\alpha_{\rm in}.
 \label{eq:firstmoments}
\end{equation}
Thus, according to our classical result, if $\vect\alpha_{\rm in}$ is
additively separable, $\vect\alpha_{\rm out}$ is additively separable
as well. And indeed, as we will see in more detail later, assuming the
tensor-product input encoding \refeqm{eq:productinput} leads directly
to classical additive separability of the means:
\begin{equation}
 \vect\alpha_{\rm in}(a,b)
 =\vect\alpha_A(a)+\vect\alpha_B(b)+\vect\alpha_{\rm aux},
 \label{eq:additivemeanfields}
\end{equation}

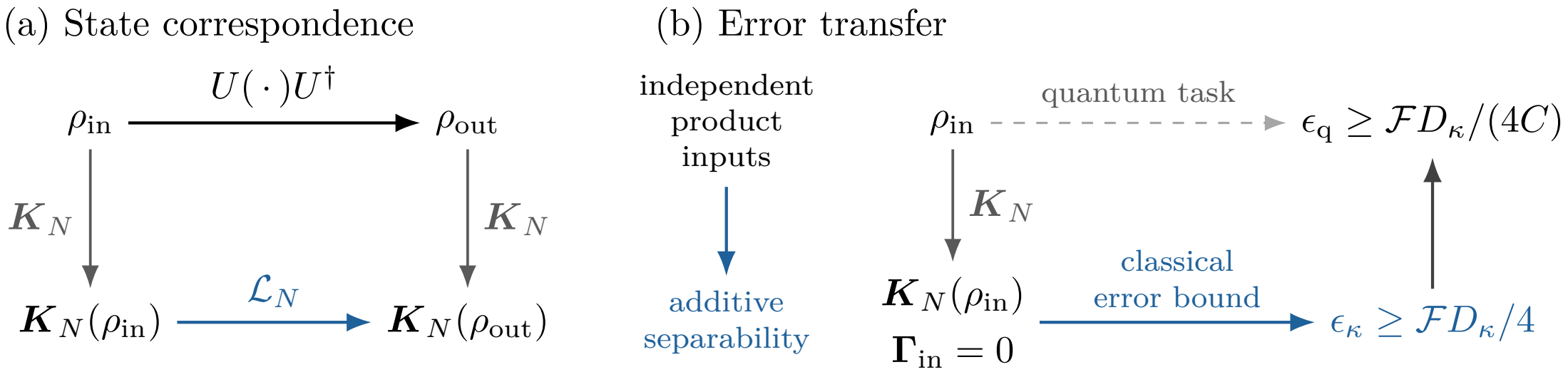
\begin{figure*}[t]
\centering
\begin{tikzpicture}[x=1cm,y=1cm,>=Latex,font=\small]
\definecolor{fieldblue}{RGB}{30,96,154}
\node[anchor=west] at (-.05,2.75) {(a) State correspondence};
\node (qin) at (.9,1.85) {$\rho_{\rm in}$};
\node (qout) at (4.4,1.85) {$\rho_{\rm out}$};
\node (cin) at (.9,0) {$\vect K_N(\rho_{\rm in})$};
\node (cout) at (4.4,0) {$\vect K_N(\rho_{\rm out})$};
\draw[->,line width=.8pt] (qin) -- node[above] {$U(\,\cdot\,)U^\dagger$} (qout);
\draw[->,fieldblue,line width=.8pt] (cin) -- node[above] {$\mathcal L_N$} (cout);
\draw[->,black!65,line width=.7pt] (qin) -- node[left] {$\vect K_N$} (cin);
\draw[->,black!65,line width=.7pt] (qout) -- node[right] {$\vect K_N$} (cout);
\begin{scope}[shift={(6.8,0)}]
 \node[anchor=west] at (-.8,2.75) {(b) Error transfer};
 \node[align=center,text width=1.65cm,font=\scriptsize]
       (product) at (0,1.85) {independent\\product inputs};
 \node[align=center,text width=1.65cm,font=\scriptsize,text=fieldblue]
       (additive) at (0,0) {additive\\separability};
 \draw[->,fieldblue,line width=.8pt] (product) -- (additive);
 \node (qexact) at (2.1,1.85) {$\rho_{\rm in}$};
 \node[align=center] (cexact) at (2.1,0)
       {$\vect K_N(\rho_{\rm in})$\\[3pt]$\vect\Gamma_{\rm in}=0$};
 \node (qerror) at (6.55,1.85)
       {$\epsilon_{\rm q}\ge\mathcal F D_\kappa/(4C)$};
 \node[text=fieldblue] (cerror) at (6.55,0)
       {$\epsilon_\kappa\ge\mathcal F D_\kappa/4$};
 \draw[->,black!65,line width=.7pt] (qexact) -- node[right] {$\vect K_N$} (cexact);
 \draw[->,fieldblue,line width=.8pt] (cexact) --
       node[above,align=center,font=\scriptsize] {classical\\error bound} (cerror);
 \draw[->,black!75,line width=.8pt] (cerror) -- (qerror);
 \draw[->,black!35,dashed,line width=.6pt] (qexact) --
       node[above,font=\scriptsize,text=black!65] {quantum task} (qerror);
\end{scope}
\end{tikzpicture}
\caption{Quantum--classical correspondence and error transfer. (a) A
  passive optical network evolves the quantum state and its cumulant
  coordinates consistently. (b) Correspondence between classical
  ($\epsilon_\kappa$) and quantum ($\epsilon_{\rm q}$) errors. In the
  quantum case we assume a tensor-product encoding, giving an additively
  separable encoding in cumulants. On an arbitrary Boolean face, we
  first calculate the classical bound in
  \refeqm{eq:binary-cumulant-gap} via the additivity defect amplitude
  $\mathcal F$ and the cumulant separation $D_\kappa$, which then by
  continuity \refeqm{eq:cumulant-state-continuity} is transferred to
  the quantum case \refeqm{eq:quantum-binary-gap}.}
\label{fig:correspondence}
\end{figure*}

That is, the classical mean evolves through the same linear network
and is also additively separable. Linear transformation of the mean
should then give an error at the output, which in turn indicates that
the underlying quantum state also differs from the correct state. Our
ultimate goal we approach below is to convert this classical error
into the error of the quantum state, see \reffig{fig:correspondence}.

The simple consideration with means obviously does not work universally,
though. First of all, many of the popular encodings have exactly zero
mean. Examples include dual-rail encoding (a variant of which-way
encoding from the previous section, where a single-photon Fock state
is located in one of two separate channels for zero and one), and single-rail
encoding, where zero photons means logical zero and one photon means
logical one. For such encodings with zero means, \refeqm{eq:firstmoments} and
\refeq{eq:additivemeanfields} give $0=0$ and are obviously useless.

As we will see, the most natural way to extend this consideration to
such cases is based on the cumulants~\cite{MandelWolf1995}, which are
connected field moments. The second cumulant gives intensity if the
mean field is zero. The second cumulant, as we see later, also forms
an additively separable classical quantity, following the linear
network, so our classical correspondence can be readily applied in
this case as well. Unfortunately, there are encodings in which both the mean and the second cumulants either vanish or give zero
information about logical variables. An example is the binomial
bosonic code proposed in Ref.~\cite{Michael2016} and implemented in
Ref.~\cite{Hu2019}, which uses
\begin{equation}
 \ket{0_L}=\frac{\ket0+\ket4}{\sqrt2},\qquad
 \ket{1_L}=\ket2.
 \label{eq:binomial-code}
\end{equation}
Both states have $\mean{\hat a}=\mean{\hat a^2}=0$ and
$\mean{\hat n}=2$. The difference between logical zero and one appears
first in the higher-order cumulants. Thus, if we want to include such
cases, we have to consider the theory for cumulants of arbitrary
order, which we do below. As we see, the higher-order cumulants also
form an additively separable set and are transformed linearly, so that
we apply our program described above to the cumulants.

To characterize the errors in the quantum state, we use the trace distance
between the actual signal state $\rho_{\rm out,sig}(x)$ and the
correct state $\rho_F(x)$ (for the logical input $x$):
\begin{equation}
 \begin{aligned}
  \epsilon_{\rm q}(x)&=D_{\rm tr}\bigl(\rho_{\rm out,sig}(x),\rho_F(x)\bigr),\\
  D_{\rm tr}(\rho,\sigma)&=\tfrac12\Tr|\rho-\sigma|.
 \end{aligned}
 \label{eq:quantum-state-error}
\end{equation}
The signal state is obtained by tracing out the auxiliary output
modes. Trace distance is the largest difference in the probability
of a measurement outcome between the two states. If both states
are pure, it is the square root of the infidelity:
\begin{equation}
 \begin{aligned}
  \epsilon_{\rm q}(x)&=\sqrt{1-F_x},\\
  1-F_x&=1-|\langle\phi_x\mid\psi_x\rangle|^2.
 \end{aligned}
 \label{eq:fidelity}
\end{equation}
Here $\ket{\psi_x}$ and $\ket{\phi_x}$ are the actual and correct
pure output states, respectively. The infidelity $1-F_x$ is the
probability that a projective test for $\ket{\phi_x}$ rejects
the actual state.

For pure states, $\epsilon_{\rm q}$ is related to the distance
between the state vectors after minimizing over their relative phase:
\begin{equation}
 \begin{aligned}
 d_x&=\min_{\theta}\norm{\ket{\psi_x}-e^{i\theta}\ket{\phi_x}},\\
 \epsilon_{\rm q}(x)&=d_x\sqrt{1-d_x^2/4}.
 \end{aligned}
 \label{eq:pure-state-vector-distance}
\end{equation}
For small $d_x$, $\epsilon_{\rm q}(x)\sim d_x$. In this way,
$\epsilon_\mathrm{q}$ behaves analogously to the classical error
$\epsilon$, which is proportional to the distance between the
classical states $D$.

After defining the error in quantum states, we can proceed further
according to our plan as given in \reffig{fig:correspondence}: we obtain the
classical error from the evolution of the cumulants, and then convert
it into the quantum error $\epsilon_{\rm q}$. Here we must keep in
mind the second difficulty: a large discrepancy in the field moments
might imply a small discrepancy in the state, making errors in
cumulants rather bad indicators of the error in the quantum states. To
see this, consider a pure state
\begin{equation}
 \ket{\psi_M}=\sqrt{1-1/M}\ket0+M^{-1/2}\ket M
 \label{eq:rare-high-photon-state}
\end{equation}
for $M\ge3$. Its trace distance from the vacuum is $M^{-1/2}$, which
tends to zero. Its mean photon number is one, and both quadrature
variances are 3/2, compared with 1/2 for the vacuum. The difference of
the moments of $\ket{\psi_M}$ and of the vacuum thus remains finite even
if the state itself approaches the vacuum as $M$ grows. A similar but even
more dramatic example is described in
Appendix~\ref{app:high-order-sensitivity}. Thus, if our states contain
amplitudes with very large photon numbers, a moment discrepancy can
remain finite even as the state error almost vanishes.

This example shows that inferring the quantum error $\epsilon_{\rm q}$
from the classical data is a resource-dependent task in the sense
that, as the photon number increases, a smaller component of the state
can still produce a large discrepancy in a field moment. We therefore
introduce a finite photon-number cutoff $N$ below. Namely, in our
consideration we limit the sum of all photon numbers in all channels,
including auxiliary channels, by the maximal number $N$. Our quantum
error estimates depend on $N$, even when the corresponding classical
estimates do not. Physically realizable states must have a finite
cutoff (except in some rather pathological cases), so this finite cutoff
will not influence the generality of our consideration.

\subsection{Cumulant formalism}
\label{sec:quantum}

Cumulants are connected field moments: the first is the mean, the
second is the covariance, and higher orders remove products of lower
moments. Cumulants provide the particular bridge between classical and
quantum: a linear optical network transforms them linearly, and the
product input preparation in \refeqm{eq:productinput} makes them
additively
separable~\cite{MandelWolf1995,MarvianSpekkens2013,Cuesta2020}. Below
we introduce this formalism in detail.

Cumulants are  introduced via the characteristic
function
\begin{equation}
 \label{eq:chi-main}
 \chi_\rho(\vect t)=\Tr\!\left[\rho
      e^{i\vect t^{\mathsf T}\hat{\vect r}}\right],
\end{equation}
where $\hat{\vect r}$ is a vector describing the two real quadratures
$\hat q_j$ and $\hat p_j$ of each mode $j$. We use $\hat a_j=(\hat q_j+i\hat p_j)/\sqrt2$ and
$[\hat q_j,\hat p_k]=i\delta_{jk}$. Here $\vect t$ is a
real parameter vector, with one entry per quadrature. The
characteristic function generates the cumulants $\vect \kappa^{(r)}$ as follows:
\begin{equation}
 \vect\kappa^{(r)}=(-i)^r
  \left.\partial_{\vect t}^{\otimes r}\log\chi_\rho(\vect t)
  \right|_{\vect t=0},
 \label{eq:cumulantdefinition-main}
\end{equation}
where the derivative tensor is written as a vector.

Assuming finitely many modes with a total photon-number cutoff $N$
mentioned above, the complete set of moments through order $2N$, or
equivalently the cumulants of orders one through $2N$, fully
determines the state. For one mode, this finite-moment
characterization is described in Refs.~\cite{Eichler2012,Filippov2012}.
Appendix~\ref{app:moment-completeness} gives a proof for the multimode
case used here.

For the tensor-product input encoding in \refeqm{eq:productinput}, the
characteristic function factorizes into one factor per input bit
and a fixed auxiliary factor. The quadrature operators on disjoint
groups of modes commute, so the exponential in \refeqm{eq:chi-main} is
a tensor product of exponentials on the individual groups. The input
state is also a tensor product, so the trace is a product of traces.
Taking the logarithm turns this product into a sum. Differentiating at
the origin therefore gives the cumulants as a sum at each
order~\cite{MarvianSpekkens2013}. Thus, the cumulants form an
additively separable classical input code at every order. For the
example with two bits corresponding to \refeq{eq:productinput}, we in
particular have:
\begin{equation}
 \vect\kappa_{\rm in}^{(r)}(a,b)
 =\vect\kappa_A^{(r)}(a)+\vect\kappa_B^{(r)}(b)
  +\vect\kappa_{\rm aux}^{(r)}.
 \label{eq:higheradditive-main}
\end{equation}
We note that in contrast to cumulants, raw higher moments can contain
products of contributions from different bits and thus  in general do not
represent additively separable encoding.

The action of the linear network \refeqm{eq:mode} on real quadratures
is also linear, $\hat{\vect r}_{\rm out}=T\hat{\vect r}_{\rm in}$,
with the corresponding real matrix $T$. The usual transformation of
quantum characteristic functions under linear optics~\cite{Cuesta2020}
gives the cumulant law
\begin{equation}
 \vect\kappa_{\rm out}^{(r)}
 =T^{\otimes r}\vect\kappa_{\rm in}^{(r)}.
 \label{eq:higherprocessor-main}
\end{equation}
Collecting orders one through $2N$ into one vector gives a single
classical linear transformation,
\begin{equation}
 \begin{aligned}
 \vect K_N(\rho)&=(\vect\kappa^{(1)},\ldots,
                         \vect\kappa^{(2N)}),\\
 \vect K_N(\rho_{\rm out})&=\mathcal L_N\vect K_N(\rho_{\rm in}),\\
 \mathcal L_N&=\bigoplus_{r=1}^{2N}T^{\otimes r}.
 \end{aligned}
 \label{eq:complete-cumulant-map}
\end{equation}
Passive optics preserves the photon cutoff, so these output data
also uniquely specify the output state.

Figure~\ref{fig:correspondence}(a) shows how we proceed with this
correspondence between the quantum evolution and its classical
cumulant counterpart. We evolve the cumulant vector $ \vect K_N(\rho)$
through the corresponding classical linear network. The input
cumulants are additively separable, so the classical bounds we
obtained in the first section apply here, giving the errors for the
cumulants $\epsilon_\kappa$. We next use these bounds to
quantify the deviation $\epsilon_{\rm q}$ of the quantum state from the
ideal one.

Importantly, we do not necessarily need all the cumulants. We can
focus on the subset of cumulants that interests us most, for instance,
the one that gives the best error bounds. As a rule, these will be the
lowest-order cumulants that differ between the states for one and
zero.

\subsection{Classical cumulant errors}
\label{sec:transferring-errors}

The classical theory developed in the previous chapter is fully
applicable to the cumulants. The cumulants of the ideal, errorless
state can have a nonzero additivity defect $\vect \Gamma$, whereas the
actual state has $\vect \Gamma=0$. We first bound the cumulant error
and then convert it to an error of the quantum state.

To keep the connection explicit, use the same labels $Y$ for the
actual output and $F$ for the ideal one. We define
as $\rho_{\rm out,sig}(x)$ the state on the signal modes, obtained
by taking the partial trace of the full output over the auxiliary
modes. The ideal state $\rho_F(x)$ is specified on the same signal
modes. Their cumulants and error are
\begin{equation}
 \begin{aligned}
 \vect K_Y(x)&=\vect K_N(\rho_{\rm out,sig}(x)),\\
 \vect K_F(x)&=\vect K_N(\rho_F(x)),\\
 \vect e_\kappa(x)&=\vect K_Y(x)-\vect K_F(x),\quad
 \epsilon_\kappa(x)=\norm{\vect e_\kappa(x)}.
 \end{aligned}
 \label{eq:cumulant-error-definition}
\end{equation}
We regard the listed real components of the cumulant tensors as a
vector and use its ordinary Euclidean norm. As for the classical
vectors, $\bar\epsilon_\kappa$ and $\epsilon_\kappa$ denote the mean
and largest errors over the inputs of particular Boolean faces.
We apply \refeqm{eq:two-maxbound} on a Boolean face with varying
bits $i,j$ and fixed values $z$, replacing $\vect Y,\vect F$ with
$\vect K_Y,\vect K_F$. This gives
\begin{equation}
 \epsilon_\kappa\ge\bar\epsilon_\kappa\ge
 \frac14\norm{\vect\Gamma_{ij}[\vect K_F](z)}.
 \label{eq:general-cumulant-maxerror}
\end{equation}

For a single output bit encoded in two local states $\sigma_0$ and
$\sigma_1$, the code separation is now a distance between cumulants:
we list the chosen real components for each state and take the
Euclidean norm of the difference of these two vectors.
For any Boolean answer, \refeqm{eq:bf4}, \refeqm{eq:D} give
\begin{equation}
 \begin{aligned}
 \epsilon_\kappa&\ge \bar \epsilon_\kappa\ge \mathcal F D_\kappa/4, \\
 D_\kappa&=\norm{\vect K_N(\sigma_1)-\vect K_N(\sigma_0)}.
 \end{aligned}
 \label{eq:binary-cumulant-gap}
\end{equation}

\subsection{From cumulant errors to quantum-state errors}
\label{sec:state-errors}

At a fixed photon cutoff $N$, nearby states have nearby cumulants. We
now use this continuity in reverse: if the cumulants must differ by a
finite amount, the actual state cannot be arbitrarily close to the
ideal one. With the error vector defined in
\refeqm{eq:cumulant-error-definition}, there is a common finite
constant $C$ such that
\begin{equation}
 \begin{aligned}
 \epsilon_\kappa(x)&=\norm{\vect K_Y(x)-\vect K_F(x)}\\
                 &\le C\epsilon_{\rm q}(x)
 \end{aligned}
 \label{eq:cumulant-state-continuity}
\end{equation}
assuming both states $\rho_F$ and $\rho_Y$ have the same cutoff $N$.
The constant $C$ depends on $N$ and the number of cumulants we
consider, but not on the input word. A simple, conservative choice for
$k$ unweighted quadrature-cumulant coordinates of orders at most $R$
is derived in Appendix~\ref{app:cumulant-state} and is given by
\begin{equation}
 C=\sqrt k\,R!\,[8(N+R)+4]^{R/2}.
 \label{eq:cumulant-state-constant}
\end{equation}
We recall that $N$ is the cutoff on the sum of all photon numbers in
all channels, including auxiliary channels. Our constant $C$ grows quite
dramatically both with $N$ and $R$. The reason for this is quite
transparent: creating and annihilating a photon in a number state
$\ket n$ gives factors of $\sqrt{n+1}$ and $\sqrt n$, respectively. A
small component of the state at large photon number can therefore have
a sizeable effect on a moment, giving the factor $N^{R/2}$ in $C$. A
moment of order $R$ involves a product of $R$ field operators, and the
conversion from moments to cumulants adds products of lower moments.
Our conservative estimate takes this into account by a factor of $R!$,
which grows faster than exponentially with $R$.
Appendix~\ref{app:high-order-sensitivity} gives an example that shows
how large a conversion constant can be.

Averaging the inequality \refeqm{eq:cumulant-state-continuity} or taking its
maximum gives:
\begin{equation}
 \bar\epsilon_{\rm q}\ge\bar\epsilon_\kappa/C,\qquad
 \epsilon_{\rm q}\ge\epsilon_\kappa/C .
 \label{eq:state-transfer}
\end{equation}

For a selected output bit, substituting \refeqm{eq:binary-cumulant-gap}
gives the common lower bound
\begin{equation}
 \epsilon_{\rm q}\ge\bar\epsilon_{\rm q}
 \ge\frac{\mathcal F D_\kappa}{4C}.
 \label{eq:quantum-binary-gap}
\end{equation}
When we retain only order $r$, we denote the corresponding
separation and continuity constant by $D_r$ and $C_r$, so
\begin{equation}
 \epsilon_{\rm q}\ge\bar\epsilon_{\rm q}
 \ge\frac{\mathcal F D_r}{4C_r}.
 \label{eq:order-r-state-gap}
\end{equation}
The mean and maximum here are both taken over the four words
of the selected Boolean face.

Cumulant completeness ensures that the separation is positive for
 any two distinct correct states within the common cutoff. This gives
 a quantum counterpart to the classical bound on each Boolean face:

\begin{theorem}[Quantum-state errors on Boolean faces]
\label{thm:combined-state-bounds}
Consider a fixed passive linear optical network, a tensor-product
input encoding, and a fixed auxiliary state. Suppose the input
and the correct outputs obey a common finite photon cutoff $N$.
For a Boolean output bit encoded in two distinct correct local
states, the mean and largest trace distances on \emph{every}
AND-like or XOR-like face satisfy
\begin{equation}
 \epsilon_{\rm q}\ge\bar\epsilon_{\rm q}
 \ge\frac{\mathcal F D_\kappa}{4C}>0,
 \label{eq:face-no-go-cumulants}
\end{equation}
where $\mathcal F=1$ and $2$ on AND-like and XOR-like faces,
respectively. Here $D_\kappa$ is the separation of the correct
states in any retained cumulants that distinguish them, and $C$
is a common continuity constant for those coordinates.
\end{theorem}

A conservative choice for $C$ is given in
\refeqm{eq:cumulant-state-constant}. As discussed in
Section~\ref{sec:manyinputs}, every nontrivial Boolean function has
at least one AND-like or XOR-like face.\footnote{For a uniformly
random truth table, the counts in Table~\ref{tab:two-bit-errors} give
expected fractions of $1/2$ for AND-like faces and $1/8$ for
XOR-like faces.} Thus exact computation is impossible under the
assumptions of the theorem.

As we see, whereas the classical lower bound on the cumulant
discrepancy is not resource-dependent, the quantum error bound depends
on the resources such as $N$ and $R$ through $C$.
For large photon numbers and high cumulant orders the
classical-to-quantum conversion gives only a rather weak bound on the
error.
On the other hand, for an error bound it is enough to keep the lowest
order that distinguishes the states for zero and one. Gaussian
continuous-variable states already differ at first or second order,
and single- and dual-rail states differ at second order. We start with
these familiar cases and then consider exemplary encodings that
require higher-order cumulants.

\subsection{Codes with nontrivial first and second cumulants}
\label{sec:lowmoments}
The cumulant error bound depends on the states used to encode logical
zero and one. For most familiar optical encodings, the first two cumulant
orders already distinguish those states. In dual-rail, single-rail,
and polarization encodings with number states, the code states
differ in their quadrature covariances. Coherent-state encodings can
differ already in their mean fields. We first show how these familiar
quantities fit into the cumulant description and give their
state-error bounds. An example of an encoding whose two logical
states have identical first and second cumulants is given in
Section~\ref{sec:higher-codes}.

\subsubsection{General cumulant-based estimates}
The first cumulants are the mean quadratures, or equivalently the
complex mean field in \refeqm{eq:firstmoments}. Here our classical
coordinates are the vector of means $\vect \alpha$. The second
cumulants are the entries of the quadrature covariance matrix:
\begin{equation}
 \begin{aligned}
 \kappa^{(2)}_{ij}(\rho)
 &=\tfrac12\mean{\delta\hat r_i\,\delta\hat r_j+
                 \delta\hat r_j\,\delta\hat r_i}_{\rho},\\
 \delta\hat r_i&=\hat r_i-\mean{\hat r_i}_{\rho}.
 \end{aligned}
 \label{eq:quadrature-covariance}
\end{equation}

To apply the error bound, we need coordinates that distinguish the
correct states $\sigma_0$ and $\sigma_1$ for logical zero and one. At
fixed order $R$, retaining fewer coordinates reduces the factor
$\sqrt{k}$ in \refeqm{eq:cumulant-state-constant}. For either of the
first two orders, a single quadrature $\hat Q$ suffices in the
situation of the present section as discussed below.

If the first cumulants differ, we choose $\hat Q$ whose mean
distinguishes the two states. In \refeqm{eq:cumulant-state-constant}
this means $k=1$ and $R=1$. Appendix~\ref{app:low-order-continuity}
gives a sharper constant $C$ for this single mean. The separation and
continuity constant are
\begin{equation}
 \begin{aligned}
 D_1&=\left|\mean{\hat Q}_{\sigma_1}-\mean{\hat Q}_{\sigma_0}\right|,\\
 C_1&=2\sqrt{2N+1}.
 \end{aligned}
 \label{eq:first-cumulant-constants}
\end{equation}

If the means coincide but the covariances differ, we choose
a quadrature direction along which the difference of the
covariance matrices gives a nonzero variance difference.
The general estimate now uses $k=1$ and $R=2$. With the
sharper constant from the same appendix, we have
\begin{equation}
 \begin{aligned}
 D_2&=\left|\operatorname{Var}_{\sigma_1}(\hat Q)
           -\operatorname{Var}_{\sigma_0}(\hat Q)\right|,\\
 C_2&=6(2N+1).
 \end{aligned}
 \label{eq:second-cumulant-constants}
\end{equation}
If, for each input word, the actual and correct outputs also have the
same mean for the selected quadrature $\hat Q$, the valid continuity
constant is modified (see Appendix~\ref{app:low-order-continuity} for
details):
\begin{equation}
 C_2=2(2N+1).
 \label{eq:second-cumulant-matched-means}
\end{equation}

Using the corresponding $D_i$ and $C_i$, the general bound becomes
\begin{equation}
 \epsilon_{\rm q}\ge\bar\epsilon_{\rm q}
 \ge\frac{\mathcal F D_i}{4C_i},\qquad i=1,2.
 \label{eq:low-order-state-gap}
\end{equation}
The mean and maximum are taken over the four words of the chosen
Boolean face. Below we provide  explicit estimations for a few widely
used exemplary encodings, which are also summarized in Table~\ref{tab:code-errors}.

\begin{table*}[!t]
\centering
\small
\renewcommand{\arraystretch}{1.2}
\caption{Cumulant-based lower bounds for specific encodings. Each
  bound holds for the mean ($\bar \epsilon_{\rm q}$) and largest
  $\epsilon_{\rm q}$ errors over the four words of the selected
  Boolean face defined by the factor $\mathcal F$ (see
  Table~\ref{tab:two-bit-errors}). The estimation depends on the total
  photon cutoff $N$ which might enter the output signal. The dual- and
  single-rail row assumes zero auxiliary mean fields. For the
  projected coherent states, $\delta$ is the separation of their
  mean quadratures.}
\label{tab:code-errors}
\begin{tabular}{@{}p{.29\textwidth}p{.15\textwidth}p{.31\textwidth}p{.17\textwidth}@{}}
\toprule
Encoding & Retained order & Lower bound & Formula \\
\midrule
Dual-rail and single-rail & Second
 & $\mathcal F/[8(2N+1)]$
 & Eqs.~\ref{eq:dualrail-cumulant-state-gap}, \ref{eq:singlerail-cumulant-state-gap}\\
Coherent CV & First
 & $\mathcal F\delta/[8\sqrt{2N+1}]$
 & \refeqm{eq:cv-cumulant-state-gap}\\
Binomial bosonic code & Fourth
 & $\dfrac{\mathcal F(6+\sqrt6/2)}{96[8(N+4)+4]^2}$
 & \refeqm{eq:binomial-cumulant-state-gap}\\
\bottomrule
\end{tabular}
\end{table*}

\subsubsection{Example 1: Dual-rail}
\label{sec:dualrail}
In dual-rail encoding the signal mean fields vanish, so we use the
second cumulant. Dual-rail is the quantum version of the
classical which-way code: each logical bit is carried by one photon
in one of two rails. For the output bit $B$, consider the variance
of $\hat q_{B0}$. The correct state for zero has one photon in this
rail and the correct state for one has vacuum. Their variances are
$3/2$ and $1/2$, respectively, since a number state $\ket n$ has
quadrature variance $n+1/2$. If the auxiliary mean fields vanish,
the actual and correct signal means also vanish. Thus the improved
second-order continuity constant applies:

\begin{equation}
 D_2=\left|\frac32-\frac12\right|=1,\qquad C_2=2(2N+1).
 \label{eq:dualrail-cumulant-data}
\end{equation}
Here $N$ bounds the actual signal photon number, including photons
supplied by auxiliaries. The classical second-cumulant error on
the selected Boolean face is $\bar\epsilon_2\ge \mathcal F D_2/4$.
Using \refeqm{eq:low-order-state-gap} therefore gives
\begin{equation}
 \epsilon_{\rm q}\ge\bar\epsilon_{\rm q}
 \ge\frac{\mathcal F D_2}{4C_2}
 =\frac{\mathcal F}{8(2N+1)}.
 \label{eq:dualrail-cumulant-state-gap}
\end{equation}
For the CNOT target, $\mathcal F=2$ across its four input words. At $N=2$
this gives $ \epsilon_{\rm q}\ge\bar\epsilon_{\rm q}
 \ge1/20$.

\subsubsection{Example 2: Single-rail}
\label{sec:singlerail}
The same vacuum and one-photon states used to describe a single
dual-rail mode can itself encode a bit. The single-rail states are
$\sigma_0=\ket0\bra0$ and $\sigma_1=\ket1\bra1$ in one mode. The
consideration here is similar to the previous example. Both $\sigma_0$
and $\sigma_1$ have zero quadrature mean. The variance of $\hat q$ is
$1/2$ for the vacuum and $3/2$ for one photon, so $D_2=1$, exactly as
in the previous case. With zero auxiliary mean fields, the actual mean
also vanishes. The same continuity constant as for one dual-rail
output mode, $C_2=2(2N+1)$, gives
\begin{equation}
 \epsilon_{\rm q}\ge\bar\epsilon_{\rm q}
 \ge\frac{\mathcal F D_2}{4 C_2}
 =\frac{\mathcal F}{8(2N+1)}.
 \label{eq:singlerail-cumulant-state-gap}
\end{equation}
For CNOT, $\mathcal F=2$. Here the full input table includes
$\ket{11}$, which contains two photons, so the total cutoff $N$ is
again at least two, giving for the minimal $N=2$ the same
estimation as in the previous section:
$ \epsilon_{\rm q}\ge\bar\epsilon_{\rm q} \ge1/20$.

\subsubsection{Example 3: Coherent CV encoding}
\label{sec:gaussian-cv}
Coherent states provide an example in which the first cumulant
already distinguishes the two logical values. For a real amplitude
$\alpha>0$, we encode zero and one as
\begin{equation}
 \ket{0_L}=\ket{-\alpha},\qquad \ket{1_L}=\ket{+\alpha}.
 \label{eq:cv-coherent-code}
\end{equation}
To apply the finite-cutoff bound, we approximate these states by
their normalized projections,
\begin{equation}
 \ket{\pm\alpha;M}
 =\frac{P_M\ket{\pm\alpha}}{\norm{P_M\ket{\pm\alpha}}},
 \label{eq:cv-projected-code}
\end{equation}
where $P_M$ projects onto the levels from zero to $M$ photons. The two
projected states still have distinct mean values of
$\hat q=(\hat a+\hat a^\dagger)/\sqrt2$. The absolute difference
$\delta$ of those means is
\begin{equation}
 \delta=2\sqrt2\,\alpha\,\frac{S_{M-1}(\alpha^2)}{S_M(\alpha^2)},
 \qquad
 S_M(u)=\sum_{n=0}^{M}\frac{u^n}{n!}.
 \label{eq:cv-mean-separation}
\end{equation}
At fixed $\alpha$, $\delta$ tends to $2\sqrt2\,\alpha$ as
$M\to\infty$ (see Appendix~\ref{app:example-cumulants}). Using
$D_1=\delta$ and $C_1$ from \refeqm{eq:first-cumulant-constants}, we
obtain
\begin{equation}
 \epsilon_{\rm q}\ge\bar\epsilon_{\rm q}
 \ge\frac{\mathcal F D_1}{4C_1}
 =\frac{\mathcal F\delta}{8\sqrt{2N+1}}.
 \label{eq:cv-cumulant-state-gap}
\end{equation}

\subsection{Example 4: Binomial bosonic code}
\label{sec:higher-codes}
The preceding examples distinguish the two logical states using
their first or second cumulants. For the binomial bosonic code in
\refeqm{eq:binomial-code}, the cumulants of the first three orders
are the same for logical zero and one. We instead use the fourth
cumulant of one quadrature. In \refeqm{eq:cumulant-state-constant}
we therefore take $k=1$ and $R=4$. The separation $D_4$ and the
constant $C_4$ are given in Appendix~\ref{app:example-cumulants}.
The resulting bound is
\begin{equation}
 \epsilon_{\rm q}\ge\bar\epsilon_{\rm q}
 \ge\frac{\mathcal F D_4}{4C_4}
 =\frac{\mathcal F(6+\sqrt6/2)}{96[8(N+4)+4]^2}.
 \label{eq:binomial-cumulant-state-gap}
\end{equation}
Table~\ref{tab:code-errors} lists this bound alongside those for
the other encodings.

\section{Discussion and conclusions}
\label{sec:discussion}
In an ordinary logic circuit, each input bit can arrive independently
of the others. We express this at the level of the physical encoding
by letting each bit supply its own contribution to the input vector.
We call the resulting encoding additively separable for the classical
case and tensor-product input encoding for the quantum one.

When speaking about classical linear computation, a fixed linear or
affine transformation preserves additive separability of encoding. If
logical zero and one are represented by two distinct output vectors,
exact computation is therefore possible only for trivial Boolean
functions. For every other Boolean function, we can say how large the
output error must be in the classical case. On each AND-like face
(cf.\ Table~\ref{tab:two-bit-errors}), at least one output has an
error of $D/4$ or more ($D$ is the distance between the vectors
representing logical zero and one). On each XOR-like face, the
guaranteed error doubles to $D/2$. The same bounds hold for the mean
error on each face. A significant number of outputs from any given
device can therefore have large errors that even a nonlinear threshold
device cannot correct. This is in agreement with Cover's
result~\cite{Cover1965}, which gives a generally larger minimal number
of large errors than follows from our approach, but our consideration
is more direct, giving also better localization of the positions of
the errors. A joint, additively nonseparable encoding, prepared using
several input bits at once, can avoid those restrictions. But, at
least in the case when a fixed encoding is used to represent all
computations, it requires exponentially many coordinates.

Transferring this result to classical all-linear computations, we
consider a tensor-product input encoding as an analog of classical
additive separability. This is because for the tensor-product input
encoding the cumulants, including means and covariances, then form an
additively separable vector of classical quantities. A linear optical
network transforms that vector linearly, allowing us to apply our
classical results. This leads to an unavoidable discrepancy of additivity
defects between the computed and required cases, giving us a lower
bound on the error pretty much in the same way as it happens in the
classical case. The back-conversion of the corresponding classical
error into the error of the quantum state leads to the dependency on
the photon cutoff because a small component at high photon number can
change a moment appreciably.

Nevertheless, the general conclusion in the quantum case remains the
same as for the classical one: with the independent input preparation
and a finite number of photons in the system, no passive linear
optical network can compute a nontrivial Boolean function exactly,
regardless of the choice of code states or auxiliary resources. In
contrast to the classical case, our lower bound on the state error for
a fixed quantum encoding decreases as the overall number of photons
increases. For example, for both dual-rail and single-rail encodings,
the second-cumulant argument gives a mean state error of at least
$1/[4(2N+1)]$ on an XOR-like face when the auxiliary mean fields
vanish ($N$ is the largest photon number state including auxiliary
photons).
Of course, many encodings (such as in CV computation) have a formally
infinite number of photons; nevertheless, in any practical realization
the photon number is finite, so the impossibility results obtained
here are applicable in such cases as well.

\section{Acknowledgments}
This work is supported by Deutsche Forschungsgemeinschaft (DFG),
project BA BA4156/12-1, as well as Germany’s Excellence Strategy within
the Cluster of Excellence PhoenixD (EXC 2122, Project ID 390833453).

\section{Use of AI}
AI was used as a tool to improve the text of the article, formulate
more general versions of some of the results, and help find or improve
some proofs and error bound estimations.


\appendix
\section{Additivity defects and errors for many inputs}
\label{app:manyinputs}
We show why the pairwise test in Section~\ref{sec:manyinputs}
detects all departures from additive separability. We vary two
bits, $x_i$ and $x_j$, while keeping the other bits at the values
specified by $z$.
The defect $\vect\Gamma_{ij}[\vect E](z)$ is the difference between
the change in $\vect E$ when $x_i$ goes from zero to one at $x_j=1$
and the change for that same flip at $x_j=0$. If the defect vanishes
on every Boolean face, changing any one of the other bits leaves the change
due to $x_i$ invariant. Repeating this over all other bits shows
that switching $x_i$ from zero to one adds a fixed vector $\vect D_i$.
Starting at the all-zero word and flipping the bits for which $x_i=1$
then gives
\begin{equation}
 \vect E(x)=\vect E(0)+\sum_{i=1}^n x_i\vect D_i.
 \label{eq:reconstructmany}
\end{equation}
This is an additively separable encoding. Conversely, substituting
\refeqm{eq:additiven} in \refeqm{eq:manygamma} makes every defect
vanish.

It matters which values we give to the bits outside the tested pair.
For example, for $E(x)=x_1x_2x_3$, vary $x_1,x_2$ and keep $x_3$
fixed. The defect $\Gamma_{12}[E](x_3)=x_3$ vanishes at $x_3=0$
and equals one at $x_3=1$. Testing every pair with all other bits
set to zero would miss this joint term.

\section{Nearby computations}
\label{app:nearby-computations}
The example in Section~\ref{sec:manyinputs} changes just one
answer of an exactly computed function. Here we show how much
two exactly computable Boolean functions must differ if they
use the same additively separable input encoding.

\begin{lemma}[Nearby computations]
\label{thm:nearby-computations}
Suppose a linear or affine device computes a Boolean function $G$
exactly with an additively separable input encoding and two distinct
correct output vectors for zero and one. If a distinct function $G'$
differs from $G$ on fewer than half the input words, then no linear
or affine device can compute $G'$ exactly with the same encoding
and output vectors.
\end{lemma}
\begin{proof}
For an additively separable input encoding, the output of either
device is an affine function of the input bits. Hence it is a
linear map of the augmented vector
$\vect v(x)=(1,x_1,\ldots,x_n)^{\mathsf T}$.
Let $S$ be the set of words on which $G$ and $G'$ agree.
We show that if $|S|>2^{n-1}$, the vectors $\vect v(x)$ for
$x\in S$ span $\mathbb R^{n+1}$.

For each bit $j$, the input words form $2^{n-1}$ pairs that
differ only in $x_j$. Since $|S|>2^{n-1}$, at least one of these
pairs lies entirely in $S$. The difference of its two augmented
vectors is $(0,\vect e_j)^{\mathsf T}$, where $\vect e_j$ is
the $j$th coordinate vector in $\mathbb R^n$. Thus the span
contains all $n$ coordinate directions with first coordinate zero.
Any $\vect v(x)$ from $S$ supplies one more independent direction
because its first coordinate is one. The rank is therefore $n+1$.

If both devices computed their functions exactly, their linear
maps on the augmented vectors would agree on this spanning set
and hence on every input. Since the vectors for zero and one are
distinct, this would give $G=G'$.
\end{proof}

The half-table threshold is sharp. With the which-way encoding,
the constant-zero function and the function that copies one
input bit are both realizable, and they differ on exactly half
the words.

\section{Independent computations from a common code}
\label{app:rank}
We derive the exact and approximate resource counts of
Section~\ref{sec:rank}. All the computations start from the same
input vector $\vect E(x)$, with $d$ scalar coordinates.
The task indexed by $S$ computes the parity of the bits in $S$ and
can use its own device matrix $L_S$ and its own fixed offset
$\vect c_S$. Its full output vector is
\begin{equation}
 \vect Y_S(x)=L_S\vect E(x)+\vect c_S.
 \label{eq:task-output-vector}
\end{equation}
We count dimensions over the field used for processing. Independently
processed real quadratures count as separate coordinates.

The signed parity
\begin{equation}
 \chi_S(x)=(-1)^{\sum_{j\in S}x_j},\qquad S\subseteq\{1,\ldots,n\},
 \label{eq:parity}
\end{equation}
specifies which of the two correct response vectors $\vect F_{S,0}$
and $\vect F_{S,1}$ the device should produce. In vector form,
\begin{equation}
 \begin{aligned}
 \vect F_S(x)&=\vect A_S+\vect B_S\chi_S(x),\\
 \vect A_S&=\tfrac12(\vect F_{S,0}+\vect F_{S,1}),\\
 \vect B_S&=\tfrac12(\vect F_{S,0}-\vect F_{S,1}).
 \end{aligned}
 \label{eq:parity-target-vector}
\end{equation}
The two correct response vectors are distinct, so $\vect B_S\ne0$.
The uniform average over input words gives
\begin{equation}
 2^{-n}\sum_x\chi_S(x)\chi_T(x)=\delta_{ST}.
 \label{eq:orthogonal}
\end{equation}
Indeed, when $S\ne T$, flipping a bit belonging to just one of the
two subsets reverses the sign of the product. When $S=T$, the
product is one for every word.

We can now compare the dimensions of the actual and correct responses.
For each word $x$, stack all vectors $\vect Y_S(x)$ for nonempty $S$
and prepend a constant coordinate $1$. The resulting vector is
$\vect Y_{\rm all}(x)$. For two bits, for example, the three output
blocks give the output vectors for the two individual bits and their
XOR. Stacking the separate device matrices and offsets in
\refeqm{eq:task-output-vector} makes $\vect Y_{\rm all}(x)$ an affine
function of $\vect E(x)$. As $x$ varies, these vectors lie in the
span of the $d$ columns of the stacked device matrix and the fixed
offset. This span has dimension at most $d+1$.

Stacking the correct outputs in the same way gives
$\vect F_{\rm all}(x)$. For any nonempty $T$, take their average with the signed
weights $\chi_T(x)$. Equations~\ref{eq:parity-target-vector}
and~\ref{eq:orthogonal} show that
$2^{-n}\sum_x\chi_T(x)\vect F_{\rm all}(x)$ is zero in every block
except $T$, where it equals $\vect B_T$. These $2^n-1$ weighted
averages are linearly independent because each occupies a different
block. The ordinary average supplies one more independent vector. Its first coordinate is $1$, whereas all the signed averages have
first coordinate zero. All these averages are linear combinations
of the correct response vectors. Since these $2^n$ averages are
linearly independent, the correct responses span a space of dimension
at least $2^n$. If every task is exact, then
$\vect Y_{\rm all}(x)=\vect F_{\rm all}(x)$ for every word, and so
\begin{equation}
 d+1\ge2^n.
 \label{eq:rank}
\end{equation}

For the approximate count, we consider how each output coordinate
varies across the truth table. The space of scalar functions on
the input words has inner product
$\langle f,g\rangle=2^{-n}\sum_x f(x)^*g(x)$, and the $2^n$
signed parities form an orthonormal basis of this space by
\refeqm{eq:orthogonal}~\cite{ODonnell2014}. Each component of
$\vect Y_S$ belongs to the same space
\begin{equation}
 W=\Span\{1,E_1,\ldots,E_d\},\qquad \dim W\le d+1,
 \label{eq:feature}
\end{equation}
where $E_j$ is the $j$th input coordinate as a function of the word.
The orthogonal projection onto $W$ is denoted by $P_W$ in this
space of functions. We apply it separately to each component of
the output vector.

The projection of the correct output gives the closest vector of
functions whose components lie in $W$. It keeps the constant
$\vect A_S$. The part of $\chi_S$ outside $W$ gives an unavoidable
error, measured by the rms norm
$\norm{\vect H}_{\rm rms}^2=2^{-n}\sum_x\norm{\vect H(x)}^2$,
\begin{align}
 \norm{\vect Y_S-\vect F_S}_{\rm rms}^2
 &\ge \norm{\vect B_S}^2
             \norm{\chi_S-P_W\chi_S}_{\rm rms}^2 \nonumber\\
 &=\norm{\vect B_S}^2
             (1-\norm{P_W\chi_S}_{\rm rms}^2).
 \label{eq:rms}
\end{align}
If every task has rms output error at most
$\varepsilon\norm{\vect B_S}$, then
$\norm{P_W\chi_S}_{\rm rms}^2\ge1-\varepsilon^2$. The empty subset gives
the constant function $1$, which is already in $W$.
Summing over the parity basis gives
\begin{equation}
 d+1\ge\dim W=\sum_S\norm{P_W\chi_S}_{\rm rms}^2
          \ge(1-\varepsilon^2)2^n.
 \label{eq:rankapprox}
\end{equation}
The equality follows because the sum is the trace of $P_W$, which
equals the dimension of its range. For scalar output levels
$+1,-1$, $\norm{\vect B_S}=1$. For levels $0,1$, the same
relative tolerance permits an absolute rms error of
$\varepsilon/2$.

\section{Completeness of moments at a photon cutoff}
\label{app:moment-completeness}
Eichler et al.~\cite{Eichler2012} and  Filippov and
Man'ko~\cite{Filippov2012} describe reconstruction of a
single mode with a photon cutoff.
Here we extend the single-mode reconstruction of Filippov and
Man'ko to finitely many modes with at most $N$
photons in total. This extension shows why we need the moments through total
order $2N$ and not more, as used in Section~\ref{sec:quantum}.

We define $P_N$ as the orthogonal projector onto the span of the
Fock states with at most $N$ photons in total. For occupation
multi-indices $\vect p,\vect q$, write $|\vect p|=\sum_jp_j$ and
$\vect p!=\prod_jp_j!$. For $|\vect p|,|\vect q|\le N$, the normally
ordered monomial has matrix elements
\begin{align}
 M_{\vect p\vect q}
 &\equiv P_N(\hat{\vect a}^{\dagger})^{\vect p}
                  \hat{\vect a}^{\vect q}P_N\nonumber\\
 &=\sum_{\vect r}
 \frac{\sqrt{(\vect p+\vect r)!(\vect q+\vect r)!}}{\vect r!}
 \ket{\vect p+\vect r}\bra{\vect q+\vect r}.
 \label{eq:moment-triangular-expansion}
\end{align}
The sum runs over nonnegative $\vect r$ for which both ket and bra
remain within the cutoff. The $\vect r=0$ term is
$\sqrt{\vect p!\vect q!}\ket{\vect p}\bra{\vect q}$. Every other
term increases the sum of the two occupations by $2|\vect r|$.

To compare the actual and correct output states for a fixed input
word, let $\Delta\rho$ be the difference of their density matrices.
If the moments agree, $\Tr(\Delta\rho M_{\vect p\vect q})=0$ for
each pair. We start with $|\vect p|+|\vect q|=2N$. At this level,
only the $\vect r=0$ term contributes to
$\Tr(\Delta\rho M_{\vect p\vect q})$, so each moment gives its own matrix
element $\bra{\vect q}\Delta\rho\ket{\vect p}$ multiplied by the
nonzero coefficient $\sqrt{\vect p!\vect q!}$.

Now suppose all matrix elements of $\Delta\rho$ with
$|\vect p|+|\vect q|>s$ are already known to vanish. For any pair with
$|\vect p|+|\vect q|=s$, every $\vect r\ne0$ term involves a
matrix element at the higher level $s+2|\vect r|$. Those terms
therefore vanish, leaving only the one element at level $s$
with the same nonzero coefficient. At each level we use every
pair $\vect p,\vect q$, including those that give coherences
(off-diagonal density-matrix elements in the Fock basis).
Repeating the step down to $s=0$ shows that the two states
coincide. All moments used have total order at most $2N$,
including the trace at order zero.

We have thus shown that normally ordered moments through order
$2N$ uniquely determine the density matrix of a state with at most
$N$ photons. To connect this result to the quadrature cumulants used
in the main text, we first recover the symmetrically ordered
quadrature moments. The cumulants give the expansion of the
logarithm of the characteristic function, so exponentiating this
expansion gives the moments through the same order. The creation
and annihilation operators are linear combinations of the
quadratures. Since each quadrature commutator replaces two operators
by a scalar, changing the ordering introduces only lower-order terms.
We can therefore recover all the normally ordered moments needed
above, so the cumulants through order $2N$ also determine the state
uniquely.

\section{From cumulants to trace distance}
\label{app:cumulant-state}
Here we derive the continuity estimate and the separate mean and
maximum error transfers used in Theorem~\ref{thm:combined-state-bounds}.

The classical error estimates use only the triangle inequality and
hold for any fixed norm. For the explicit continuity constants here,
we use the Euclidean norm of $k$ unweighted real quadrature-cumulant
coordinates. Both states are compared using the trace distance in
\refeqm{eq:quantum-state-error}. We bound each cumulant difference
by this distance.

We first bound a single quadrature acting on a vector $\ket\psi$
with at most $M$ photons. The annihilation and creation operators
act on a number state $\ket n$ in one mode with factors $\sqrt n$
and $\sqrt{n+1}$, respectively. Therefore
$\norm{\hat a_j\ket\psi}\le\sqrt M\norm{\ket\psi}$ and
$\norm{\hat a_j^\dagger\ket\psi}\le\sqrt{M+1}\norm{\ket\psi}$.
The triangle inequality for $\hat Q=\hat q_j$ or $\hat p_j$ gives
\begin{equation}
 \begin{aligned}
 \norm{\hat Q\ket\psi}
 &\le\frac{\sqrt M+\sqrt{M+1}}{\sqrt2}\norm{\ket\psi}\\
 &\le\sqrt{2M+1}\norm{\ket\psi}.
 \end{aligned}
 \label{eq:quadrature-norm-cutoff}
\end{equation}
The last step uses $(u+v)^2\le 2(u^2+v^2)$ with
$u=\sqrt M$ and $v=\sqrt{M+1}$.

We now use this bound for a symmetrically ordered moment of order $s$
with total photon-number cutoff $N$. For quadratures
$\hat Q_1,\ldots,\hat Q_s$, each chosen as either $\hat q_j$ or
$\hat p_j$ for some mode $j$, the moment is
\begin{equation}
 \begin{aligned}
 \mu_{\{1,\ldots,s\}}(\rho)&=\Tr(\rho\hat O),\\
 \hat O&=\frac{1}{s!}\sum_{\pi\in\mathfrak S_s}
       \hat Q_{\pi(1)}\cdots\hat Q_{\pi(s)},
 \end{aligned}
 \label{eq:weyl-moment}
\end{equation}
where $\mathfrak S_s$ is the set of permutations of the $s$ positions.
Each factor can raise the largest intermediate photon
number by at most one. Before successive factors the corresponding
cutoffs are therefore $N,N+1,\ldots,N+s-1$. Applying
\refeqm{eq:quadrature-norm-cutoff} at each step gives
\[
 \norm{\hat Q_s\cdots\hat Q_1\ket\psi}
 \le \left[\prod_{j=0}^{s-1}\sqrt{2(N+j)+1}\right]\norm{\ket\psi}.
\]
For $s\le R$, every factor is bounded by
$B=\sqrt{2(N+R)+1}$, so the product is at most $B^s$.
The symmetrized product averages terms with this same bound,
and the final projection cannot increase the norm. Thus
$\norm{P_N\hat O P_N}\le B^s$.

Each raw moment $\mu_J$ therefore satisfies
\begin{equation}
 \begin{aligned}
 |\mu_J(\rho)|&\le B^{|J|},\\
 |\mu_J(\rho)-\mu_J(\sigma)|
 &\le2B^{|J|}D_{\rm tr}(\rho,\sigma).
 \end{aligned}
 \label{eq:moment-state-continuity}
\end{equation}

A cumulant of order $s$ is the moment of order $s$ plus terms
containing products of lower-order moments:
\begin{equation}
 \kappa_{i_1\ldots i_s}
 =\sum_{\pi\in\mathcal P_s}(-1)^{|\pi|-1}(|\pi|-1)!
       \prod_{J\in\pi}\mu_J,
 \label{eq:cumulant-partitions}
\end{equation}
where $\mathcal P_s$ is the set of partitions of the $s$ index
positions and $\mu_J$ is the corresponding Weyl moment. For a partition with $b$ blocks, replace one moment factor at a
time by its counterpart for the other state. Each replacement
uses the second bound in \refeqm{eq:moment-state-continuity} on
the changed factor and the first bound on all others. Summing the
$b$ replacements and including the coefficient $(b-1)!$ gives
$2b!B^sD_{\rm tr}$ for this partition. Hence
\begin{equation}
 |\kappa_{i_1\ldots i_s}(\rho)-\kappa_{i_1\ldots i_s}(\sigma)|
 \le2B^sD_{\rm tr}\sum_{\pi\in\mathcal P_s}|\pi|!.
 \label{eq:cumulant-coordinate-continuity}
\end{equation}
The sum counts ordered set partitions and is at most $s!2^{s-1}$:
sort the elements within each block, concatenate the blocks, and
mark their boundaries. This encodes an ordered partition by a
permutation and a subset of the $s-1$ possible cuts. Thus each
coordinate difference is at most $s!(2B)^sD_{\rm tr}$. Combining $k$
coordinates with $s\le R$ gives
\begin{equation}
 \norm{\vect K(\rho)-\vect K(\sigma)}
 \le\sqrt k\,R!(2B)^R D_{\rm tr}.
 \label{eq:cumulant-vector-continuity}
\end{equation}
This proves \refeqm{eq:cumulant-state-continuity} with the
constant in \refeqm{eq:cumulant-state-constant}. For the
maximum-coordinate norm the factor $\sqrt k$ can be omitted.

The same constant $C$ works for every input word, so taking the
mean gives $\bar\epsilon_\kappa\le C\bar\epsilon_{\rm q}$.
Taking the largest error gives $\epsilon_\kappa\le C\epsilon_{\rm q}$.
These are the two inequalities in \refeqm{eq:state-transfer}.
Completeness of the retained coordinates is unnecessary for this
step: any nonzero cumulant discrepancy already witnesses a state
error.

\section{Continuity bounds for the first two cumulants}
\label{app:low-order-continuity}
Here we sharpen the general continuity estimate in
\refeqm{eq:cumulant-state-constant} for one quadrature mean or variance.
The aim is the same as in \refeqm{eq:cumulant-state-continuity}:
to bound the change of the selected cumulant between $\rho$ and
$\sigma$ by a constant times $\epsilon_{\rm q}=D_{\rm tr}(\rho,\sigma)$.
We assume both states lie in the common photon cutoff $N$.

We can introduce a normalized quadrature direction as
$\hat Q=\sum_j(u_j\hat q_j+v_j\hat p_j)$, with real coefficients
satisfying $\sum_j(u_j^2+v_j^2)=1$. This is the position quadrature
of the mode $\hat b=\sum_j(u_j-i v_j)\hat a_j$. The normalized
mode coefficients extend to a unitary mode basis, which preserves
the total photon number. We can thus apply
\refeqm{eq:quadrature-norm-cutoff} to $\hat Q$. With
$B=\sqrt{2N+1}$, every normalized $\ket\psi$ in our space with a cutoff
satisfies $\norm{\hat Q\ket\psi}\le B$. Consequently, the projection of
$\hat Q$ to
the cutoff space,
$P_N\hat QP_N$, has operator norm at most $B$. The operator
$P_N\hat Q^2P_N$ is positive and has norm at most $B^2$, since
$\bra\psi\hat Q^2\ket\psi=\norm{\hat Q\ket\psi}^{2}$.

The difference of expectations of a projected operator
$A=P_{N}BP_{N}$ (with $B$ equal to either $\hat Q$ or $\hat Q^2$)  
is bounded by $|\Tr[A(\rho-\sigma)]|\le \norm{A}\norm{\rho-\sigma}_1$
according to H\"older's
inequality for Schatten norms~\cite{Watrous2018}; here $\norm{\cdot}_1=\Tr|\cdot|$ is the
trace norm and it is taken into account that the Schatten reciprocal
norm $1^*$ is the standard matrix norm. Since
$\norm{\rho-\sigma}_1=2D_{\rm tr}(\rho,\sigma)= 2\epsilon_{\rm q}$, we obtain
\begin{equation}
 \begin{aligned}
 |m_\rho-m_\sigma|&\le 2B\epsilon_{\rm q},\\
 \left|\mean{\hat Q^2}_\rho-\mean{\hat Q^2}_\sigma\right|
 &\le 2B^2\epsilon_{\rm q}.
 \end{aligned}
 \label{eq:quadrature-moment-differences}
\end{equation}
where $m_\rho=\mean{\hat Q}_{\rho}$ and
$m_\sigma=\mean{\hat Q}_{\sigma}$. Taking into account the definition
of $C$ \refeqm{eq:cumulant-state-continuity}, the first line gives
$C_1=2\sqrt{2N+1}$ for the mean.

For the second cumulant, the variance is
$\operatorname{Var}_{\rho}(\hat Q)=\mean{\hat Q^2}_\rho-m_\rho^2$.
The bound $|m_\rho|,|m_\sigma|\le B$ then gives
\begin{equation}
 |m_\rho^2-m_\sigma^2|
 =|m_\rho-m_\sigma|\,|m_\rho+m_\sigma|
 \le 4B^2\epsilon_{\rm q}.
 \label{eq:quadrature-mean-square-difference}
\end{equation}
The difference of the variances is the difference of the second
moments minus the difference of the squared means. By the triangle
inequality and the bounds in \refeqm{eq:quadrature-moment-differences}
and \refeqm{eq:quadrature-mean-square-difference},
\begin{equation}
 \begin{aligned}
 &|\operatorname{Var}_{\rho}(\hat Q)
       -\operatorname{Var}_{\sigma}(\hat Q)|\\
 &\quad\le |\mean{\hat Q^2}_\rho-\mean{\hat Q^2}_\sigma|
                +|m_\rho^2-m_\sigma^2|\\
 &\quad\le (2B^2+4B^2)\epsilon_{\rm q}.
 \end{aligned}
\end{equation}
This gives $C_2=6B^2=6(2N+1)$. If $m_\rho=m_\sigma$, the contribution
from the squared means vanishes, and $C_2=2(2N+1)$ suffices.

\section{Sensitivity of high-order cumulants}
\label{app:high-order-sensitivity}
The example below explains the high-order sensitivity discussed
in Section~\ref{sec:state-errors}. To see how large the conversion
constant $C$ can be, consider a sequence of states that approach the
vacuum while their order-$N$ cumulants differ from the vacuum
value by nearly one.

For odd $N>0$, consider the normalized one-mode state
\begin{equation}
 \ket{\psi_N}=\sqrt{1-p_N}\ket0+\sqrt{p_N}\ket N,
 \qquad p_N=\frac{2^{N-2}}{N!}.
 \label{eq:high-order-small-amplitude}
\end{equation}
Its infidelity with vacuum is $p_N$ and its trace distance to vacuum
is $\sqrt{p_N}$. Up to an algebraic prefactor,  $p_N$ can be
approximated as $(2e/N)^N$ using Stirling's formula. Thus $p_N$ and $\sqrt{p_N}$
both decrease faster than any fixed exponential in $N$.

If we consider moments
$\mean{\hat q^k}_\psi = \langle \psi | \hat q^k | \psi \rangle$ of
$\hat q=(\hat a+\hat a^\dagger)/\sqrt2$, we observe that every odd
moment below order $N$ vanishes: diagonal matrix elements for odd
moments vanish by parity, and fewer than $N$ operators cannot connect
$\ket0$ to $\ket N$. For odd total order $N$, every partition into
more than one block contains a lower odd moment. The moment--cumulant
formula therefore reduces to
\begin{equation}
 \begin{aligned}
 \kappa^{(N)}(q)
 &=\mean{\hat q^N}\\
 &=2\sqrt{p_N(1-p_N)}\frac{\sqrt{N!}}{2^{N/2}}
 =\sqrt{1-p_N}.
 \end{aligned}
 \label{eq:high-order-cumulant-example}
\end{equation}
Vacuum has zero cumulant at this order. At $N=25$ the
trace distance is $\sqrt{p_N}\simeq7.35\times10^{-10}$, while
the cumulant difference is still nearly one. Thus, when we retain
this cumulant, any conversion constant $C_N$ in
\refeqm{eq:cumulant-state-continuity} must obey
\[
 C_N\ge\frac{\sqrt{1-p_N}}{\sqrt{p_N}}.
\]
Already at $N=25$ the lower bound on $C_N$ is about $1.36\times10^9$.
As $N$ grows, the required constant grows at least as fast as this
ratio, which increases faster than any fixed exponential in $N$.

\section{Cumulant bounds for projected coherent states and the binomial code}
\label{app:example-cumulants}

For the continuous-variable example, we consider the projected states
as described in the main text.
In the number basis the normalized coefficients for these states are
$(\pm\alpha)^n/\sqrt{n!S_M(\alpha^2)}$ for $0\le n\le M$ and zero
otherwise, with $S_M$ defined in \refeqm{eq:cv-mean-separation}.
Since $\hat a\ket n=\sqrt n\ket{n-1}$, applying $\hat a$ gives
\begin{equation}
 \hat a\ket{\pm\alpha;M}
 =\frac{\pm\alpha}{\sqrt{S_M(\alpha^2)}}
  \sum_{n=0}^{M-1}\frac{(\pm\alpha)^n}{\sqrt{n!}}\ket n .
\end{equation}
Taking the inner product with the original state gives
$S_{M-1}(\alpha^2)$ from the overlapping number-state components and
$S_M(\alpha^2)$ from the two normalization factors, where
$S_M(u)=\sum_{n=0}^{M}\frac{u^n}{n!}$ (cf. \refeqm{eq:cv-mean-separation}). Thus
$\mean{\hat a}_\pm=\pm\alpha S_{M-1}(\alpha^2)/S_M(\alpha^2)$, and
the separation of the two $\hat q$ means is
\begin{equation}
 \delta=2\sqrt2\,\alpha
  \left(1-\frac{\alpha^{2M}}{M!\,S_M(\alpha^2)}\right).
\end{equation}
The subtracted fraction is the probability of finding exactly $M$
photons in the projected state. At fixed $\alpha$, it decreases as
$M$ increases and becomes small once $M$ is sufficiently above
$\alpha^2$. Thus $\delta$ tends toward $2\sqrt2\,\alpha$ for $M\to\infty$.

For the binomial code in \refeqm{eq:binomial-code}, both states
have even number parity, so their odd moments vanish.
Their first and second cumulants agree, so the difference of
their fourth $\hat q$ cumulants is the difference of their fourth
$\hat q$ moments. Expanding $\hat q^4$ gives
$\bra n\hat q^4\ket n=3(2n^2+2n+1)/4$ and
$\bra0\hat q^4\ket4=\sqrt{24}/4$. The two fourth moments
are therefore $63/4+\sqrt6/2$ and $39/4$, respectively.
Using \refeqm{eq:cumulant-state-constant} with $k=1$ and $R=4$ gives
\begin{equation}
 D_4=6+\sqrt6/2,\qquad C_4=24[8(N+4)+4]^2.
 \label{eq:binomial-cumulant-data}
\end{equation}

\end{document}